\documentclass[5p,times,twocolumn]{elsarticle}

\usepackage{amssymb}
\usepackage{amsmath}
\usepackage{booktabs}
\usepackage{tabularx}
\usepackage{makecell}
\usepackage{array}
\usepackage{microtype}
\PassOptionsToPackage{hyphens}{url}
\usepackage{url}
\usepackage[colorlinks=true,linkcolor=blue,citecolor=blue,urlcolor=blue,pdftitle={A Memory-Efficiency Evaluation Framework for GPU-Based CFD Solvers: Theoretical Lower Bounds, Cost Modeling, and Guided Optimization},pdfauthor={Hanbing Zou, Haotian Chen, Haocheng Wen, Bing Wang}]{hyperref}

\biboptions{sort&compress}

\newcommand{\nestedcall}{\raisebox{0.15ex}{\rotatebox[origin=c]{180}{$\Lsh$}}}

\makeatletter
\def\ps@pprintTitle{\let\@oddhead\@empty\let\@evenhead\@empty\def\@oddfoot{\hbox to \textwidth{\footnotesize\itshape Preprint\hfill\@date}}\let\@evenfoot\@oddfoot}
\makeatother

\begin{document}

\begin{frontmatter}

\title{A Memory-Efficiency Evaluation Framework for GPU-Based CFD Solvers: Theoretical Lower Bounds, Cost Modeling, and Guided Optimization}

\author[sae]{Hanbing Zou}
\author[sae]{Haotian Chen}
\author[iae]{Haocheng Wen\corref{cor1}}
\ead{wen@tsinghua.edu.cn}
\author[sae,iae]{Bing Wang}
\cortext[cor1]{Corresponding author.}

\affiliation[sae]{organization={School of Aerospace Engineering, Tsinghua University},
            city={Beijing},
            postcode={100084},
            country={PR China}}

\affiliation[iae]{organization={Institute for Aero Engine, Tsinghua University},
            city={Beijing},
            postcode={100084},
            country={PR China}}

\begin{abstract}
In GPU-based three-dimensional computational fluid dynamics simulations, memory capacity often becomes the primary bottleneck before computational speed, limiting the number of grid cells per GPU and forcing simulations onto more GPUs. However, existing evaluations lack a clear reference metric to assess a solver's memory utilization, namely its efficiency in translating available memory into usable grid capacity. Inspired by the Roofline model, which evaluates performance against theoretical limits, this study proposes an evaluation framework that establishes the minimum memory inherently required by a given algorithm as the theoretical memory lower bound, defines memory efficiency accordingly, and combines it with computational speed to estimate the required GPU count and total GPU-hour cost for a target simulation. As a case study, we applied this framework to JANC, a JAX-based three-dimensional reacting flow solver. Evaluating individual modules and the full time step identified relatively low efficiency in the point-implicit chemical integration and MUSCL reconstruction modules and yielded a full-step memory efficiency of 7.4\% for the baseline implementation, indicating that the solver's actual memory footprint was substantially higher than the theoretical lower bound. Further analysis revealed that this memory overhead mainly arose from implementation-level redundancy within these modules and a large number of intermediate fields retained in global memory across module boundaries. To address these two issues, we eliminated the internal redundancy in these modules and fused consecutive modules so that temporary intermediate variables no longer needed to be stored in memory. After optimization, the full-step memory efficiency increased to 62.8\%, enabling a single 16 GB Tesla V100 GPU to accommodate 94.8 million grid cells. Furthermore, Roofline analysis indicated that the solver transitioned from a memory-bandwidth-bound to a compute-bound regime, achieving more than a sixfold speedup. Cost evaluation using this framework showed that, for a three-dimensional reacting flow simulation with 100 million grid cells over 10,000 time steps, these improvements reduced the required number of GPUs by a factor of 8.5 and lowered the total cost from 35.9 to 5.54~$\mathrm{GPU\cdot h}$, demonstrating the framework's utility in guiding memory optimization for GPU-based computational fluid dynamics solvers.
\end{abstract}


\end{frontmatter}

\section{Introduction}
\label{sec:intro}
Computational fluid dynamics (CFD) has become a crucial numerical tool for studying aerospace propulsion, high-speed aerothermodynamics, and complex reacting flows~\cite{slotnick2014}. However, the computational cost of high-fidelity three-dimensional (3D) unsteady simulations remains prohibitive: the grid-size requirements for large-eddy simulation (LES) and direct numerical simulation (DNS) of high-Reynolds-number turbulence grow rapidly following a power law with the Reynolds number~\cite{choi2012}; meanwhile, incorporating multi-species detailed chemical kinetic mechanisms into high-speed compressible reacting flows and detonation problems not only substantially increases the number of transported variables, but also introduces severe chemical stiffness and nonlinear thermodynamic inversion, incurring heavy computational and memory overhead~\cite{lu2009,niemeyer2014}. Consequently, this high computational cost has long constrained the routine application of large-scale, high-resolution 3D simulations~\cite{slotnick2014,niemeyer2014}.

In recent years, leveraging their high concurrent floating-point throughput and memory bandwidth, graphics processing units (GPUs) have driven modern solvers toward massively parallel acceleration~\cite{niemeyer2014,reguly2020}. Representative codes include general-purpose high-order and turbulence solvers such as PyFR~\cite{witherden2014}, STREAmS-2.0~\cite{bernardini2023}, OpenSBLI~\cite{lusher2021}, and NekRS~\cite{fischer2022}, as well as HTR~\cite{direnzo2020} and PeleC~\cite{henrydefrahan2023} tailored for multi-GPU reacting flow simulations. Meanwhile, solvers built upon high-level tensor frameworks such as JAX, including JAX-Fluids~\cite{bezgin2023,bezgin2025} and JANC~\cite{wen2026}, have also attracted considerable attention owing to their ease of programming and portability across hardware platforms. Although GPU floating-point performance has continued to advance rapidly, the capacity growth of per-device high-bandwidth memory (HBM) has lagged significantly behind and remains costly~\cite{reguly2020,kolev2021}. In 3D multi-species reacting flow computations, in addition to conserved states, auxiliary thermodynamic variables, and ghost cells, spatial reconstruction, interface flux evaluation, and chemical integration readily generate massive amounts of global intermediate data~\cite{niemeyer2014,curtis2017}. Consequently, memory capacity often supersedes computational speed as the hard bottleneck constraining the maximum grid size per GPU, forcing simulations to use more GPUs and thereby inflating inter-GPU communication overhead and total GPU-hour costs~\cite{kolev2021,abdelfattah2021}.

Existing studies on the performance evaluation and memory optimization of GPU solvers have mainly focused on three areas. First, performance modeling relies largely on the Roofline model and its hierarchical extensions to identify compute and bandwidth bottlenecks~\cite{williams2009,yang2020}, yet an analogous theoretical reference for memory capacity is still lacking. Second, memory assessments typically report only the maximum number of grid cells per GPU or the measured memory footprint per cell on specific hardware~\cite{bernardini2023,fischer2022,henrydefrahan2023}, making it difficult to separate the intrinsic requirements of numerical schemes from the redundancy introduced by code implementation. Third, efforts to reduce memory consumption have focused primarily on low-storage Runge--Kutta schemes~\cite{williamson1980,kennedy2000}, operator fusion, and cache blocking~\cite{abdelfattah2021,wahib2014,akkurt2024}. However, a theoretical memory lower bound and efficiency evaluation framework independent of specific programming frameworks remains absent in the literature. As a result, it is difficult to accurately determine whether memory bottlenecks stem from implementation redundancy within individual functional modules or from the accumulation of intermediate fields across multiple stages. Moreover, it remains unclear where operator fusion encounters hardware constraints and yields diminishing returns, and memory utilization on a single GPU has not yet been unified with computational cost in GPU-hours within a single modeling framework.

To address these limitations, the present study draws an analogy to the limit analysis of the Roofline model and establishes an evaluation framework for the theoretical memory lower bound, memory efficiency, and computational cost in GPU-hours for GPU solvers. Using the 3D compressible reacting flow solver JANC as a case study, we further conduct systematic diagnostics and optimization. The remainder of this paper is organized as follows. Section~\ref{sec:framework} formulates the theoretical memory lower bounds at both the module and full-step levels, defines the memory efficiency metric, and develops a computational cost model for large-scale simulations. Section~\ref{sec:setup} introduces the numerical methods of the 3D reacting flow solver JANC, derives its theoretical lower bounds, and details the evaluation and verification protocols. Section~\ref{sec:experiments} performs memory efficiency diagnostics on a single GPU for both individual modules and full time steps, presents progressive operator fusion optimizations along with a microarchitectural bottleneck analysis, and quantitatively evaluates the required number of GPUs and computational cost in GPU-hours for simulations with on the order of $10^8$ cells. Finally, Section~\ref{sec:conclusions} summarizes the main conclusions of this study.

\section{Theoretical framework and evaluation metrics}
\label{sec:framework}
This section aims to establish an evaluation methodology for GPU memory efficiency and computational cost that is independent of specific programming frameworks and hardware details. Designed for numerical solvers that rely on GPU memory as the primary computational storage medium, this methodology applies to various discretization forms, including structured grids, unstructured grids, body-fitted curvilinear grids, adaptive mesh refinement (AMR), and meshless or particle methods. It is also compatible with diverse numerical schemes, such as finite volume and finite difference methods, as well as explicit time marching, implicit iterative solvers, and implementations in single, double, or mixed precision. Any solver whose core computational procedure has a well-defined discretization size and clear input and output data interfaces can be incorporated into this framework for quantitative evaluation.

Inspired by the Roofline model in performance analysis, which uses physical hardware limits as a reference~\cite{williams2009}, this section follows the fundamental principle that the total size of data required to reside simultaneously in GPU memory at any given instant constitutes a lower bound on storage capacity~\cite{buchsbaum2004}. First, we establish modeling assumptions and a dimensionless measurement basis applicable to various GPU flow solvers. Next, we present a unified expression for the theoretical memory lower bound; accounting for the typical sequential execution of multiple stages in CFD solvers, we further distinguish the derivations at two evaluation levels, namely individual modules and full time steps. Finally, on this basis, we define a memory efficiency metric for a single GPU and formulate a computational cost model in GPU-hours for large-scale multi-GPU simulations.

\subsection{Modeling assumptions and measurement basis for the memory lower bound}
\label{sec:assumptions}
To fairly evaluate the memory utilization efficiency of different codes, it is necessary to determine a theoretical memory lower bound that is independent of specific code implementations, starting from the minimum storage requirements of the algorithm and its interfaces. Consider a discretized computational domain containing $N$ interior grid cells; for other numerical methods such as finite element, spectral element, or particle methods, $N$ may alternatively denote the total number of degrees of freedom or particles. To enable a unified comparison across codes in single, double, and mixed precision, we adopt the byte length of a single-precision floating-point number, $b = 4\ \mathrm{B}$, as a fixed reference unit~\cite{ieee754_2019}, and normalize the memory footprint in bytes, $M$, into a dimensionless per-cell storage metric $K$~\cite{flater2020}:

\begin{equation}
K = \frac{M}{Nb}
\label{eq:k_def}
\end{equation}
Physically, $K$ represents the average number of equivalent single-precision scalars stored per computational cell (reported in FP32 scalars/cell, where $1\ \mathrm{FP32\ scalar/cell} = 4\ \mathrm{B/cell}$). If a code involves double-precision numbers (8 B), half-precision numbers (2 B), or integers, each data type is accumulated into the numerator $M$ according to its actual byte size. Unless otherwise stated, all theoretical lower bounds, measured peak memory footprints, and per-cell memory breakdowns in the remainder of this paper are expressed in terms of $K$ (FP32 scalars/cell). The derivation of the theoretical memory lower bound rests on the following two assumptions.

\textbf{Assumption 1 (Computational data reside entirely in GPU memory):} All physical field data required by the evaluated object, together with supporting data such as grid geometry, topological indices, and physical property parameters, reside entirely in GPU memory according to the data structures and precision selected by the code. During computation, no data are staged through host memory or disk storage, nor is dynamic data compression applied.

\textbf{Assumption 2 (Only simultaneous, non-overlapping global data are counted toward the memory lower bound):} The theoretical memory lower bound counts only the global data that must reside simultaneously in GPU memory at the instant of evaluation. Local variables that are computed and discarded solely within the current cell or grid face, and whose storage size is independent of $N$, are excluded; conversely, any global data that must be passed across cells or modules must be counted. If subsequent steps or neighboring cells still need to read the old values, or if the interface specifies that the inputs are read-only, overwriting in place is not permitted, and both the old and new data must coexist in memory and be counted together; conversely, any single memory block referenced under multiple variable names in the code is counted only once.

Under both assumptions, the theoretical memory lower bound accounts only for the actual byte size of these data themselves. Runtime overhead, such as memory pools reserved by programming frameworks, memory alignment, and memory fragmentation, is excluded from the lower bound and is instead reflected in the measured memory footprint.

\subsection{Derivation of the theoretical memory lower bound}
\label{sec:lower_bound}
Based on the two assumptions above, for any given computational task, the theoretical memory lower bound is given by the total size of non-overlapping global data that must reside simultaneously in GPU memory during computation. This encompasses the input data, output data, persistent supporting data, and any additional working data that must be retained simultaneously under Assumption 2. After normalization according to Eq.~(\ref{eq:k_def}), the unified expression for the theoretical memory lower bound is written as

\begin{equation}
\underline{K} = \frac{B_X + B_Y + B_C + B_W}{Nb}
\label{eq:k_lb}
\end{equation}
where $B_X$, $B_Y$, $B_C$, and $B_W$ denote the sizes in bytes of the input data, output data, persistent supporting data, and additional working data, respectively. The persistent supporting data refer to static global data that are predetermined by the case configuration, grid discretization, or physical model and remain invariant throughout the computation, such as geometric metrics for body-fitted grids, connectivity indices for unstructured grids, block indices for adaptive mesh refinement, and tables of thermophysical constants. The additional working data refer to dynamic global data that must be retained simultaneously during time marching under Assumption 2, such as historical flow fields or working vectors (for example, those required by multistep schemes, classical fourth-order Runge--Kutta methods, or implicit linear solvers); for cases that do not require such data, $B_W = 0$.

In practical CFD solvers, advancing the flow field is typically accomplished through a sequence of functional stages, including boundary filling, spatial reconstruction, interface flux evaluation, source term integration, and state updates, with global data exchanged between stages in GPU memory. Accordingly, the present study applies Eq.~(\ref{eq:k_lb}) at two evaluation levels: the module level ($\underline{K}_{\mathrm{mod}}$) and the full-step level ($\underline{K}_{\mathrm{step}}$). Specifically, an \textbf{individual module} is defined as a single computational stage isolated from the solver with well-defined input and output interfaces, which serves to diagnose implementation redundancy within that module. In contrast, a \textbf{full time step} is defined as the complete procedure that chains all functional modules and substeps in the solution sequence to complete one time-marching step ($U^n \rightarrow U^{n+1}$) or one steady or implicit outer iteration, serving to evaluate the overall memory utilization of the solver and guide optimization across modules.

It should be noted that $\underline{K}_{\mathrm{step}}$ is not simply the sum of the individual $\underline{K}_{\mathrm{mod}}$ values and may even be smaller than the theoretical lower bound of a single module. The key reason lies in the different roles of the intermediate data passed between modules. Consider the adjacent spatial reconstruction and interface flux modules in a finite volume method as an example. When tested individually, the left and right states on all grid faces, $(q_L, q_R)$, and the interface fluxes, $F$, serve as external outputs or inputs, respectively, and must therefore be allocated as global arrays in GPU memory and counted toward $B_Y$ or $B_X$. Within a full time step, however, the external interface retains only the flow fields at the beginning and end of the step. The face arrays mentioned above thus become internal intermediate data: when modules are invoked sequentially, they can be overwritten and reused by subsequent modules; when kernels are fused, they can be computed and discarded directly in on-chip registers without allocating global memory. 

In addition, the persistent supporting data $B_C$ required for evaluation are counted separately according to the actual scope needed by an individual module or by the full time step. When extending this framework to other grid types or numerical schemes, the accounting scope can be verified item by item against Table~\ref{tab:appA_contract} in the Appendix.

\subsubsection{Examples of calculating the theoretical memory lower bound}
\label{sec:lb_examples}
To illustrate how to calculate the theoretical memory lower bound using Eq.~(\ref{eq:k_lb}), we demonstrate the derivation for a finite volume solver on a single-block 3D uniform Cartesian grid. It should be noted that for unstructured grids, body-fitted curvilinear grids, or adaptive mesh refinement grids, geometric metrics and topological connectivity data that grow with the grid size $N$ must be counted toward $B_C$ according to their actual byte sizes. As this demonstration considers a single-block uniform Cartesian grid, the grid spacings and tables of thermophysical constants consist only of a small number of constants independent of $N$; consequently, $B_C/(Nb) \rightarrow 0$ for large $N$, and the theoretical memory lower bound is determined primarily by the flow field data that must reside simultaneously in memory.

We first define the grid and variable parameters for the case. Consider a 3D computational domain containing $N = n_x n_y n_z$ interior grid cells, where each cell stores $D$ independent conserved variables and $D_a$ auxiliary variables, all counted as single-precision scalars. After padding $n_g$ layers of ghost cells along each side of the three coordinate directions, the total number of cells including ghost cells is $N_g = (n_x + 2n_g)(n_y + 2n_g)(n_z + 2n_g)$. The total number of grid faces, including both interior faces and physical boundary faces, is $N_f = (n_x + 1)n_y n_z + n_x(n_y + 1)n_z + n_x n_y(n_z + 1)$. Accordingly, the expansion ratio $r_g$ and the face-to-cell ratio $r_f$ of the 3D Cartesian grid are defined as

\begin{equation}
\begin{aligned}
r_g &= \frac{N_g}{N} = \left(1 + \frac{2n_g}{n_x}\right)\left(1 + \frac{2n_g}{n_y}\right)\left(1 + \frac{2n_g}{n_z}\right), \\
r_f &= \frac{N_f}{N} = 3 + \frac{1}{n_x} + \frac{1}{n_y} + \frac{1}{n_z}
\end{aligned}
\label{eq:grid_ratios}
\end{equation}
\textbf{Example 1 (Spatial reconstruction module):} Consider the individual module $q_g \rightarrow (q_L, q_R)$, which takes the primitive variable field including ghost cells, $q_g$, as input and reconstructs the left and right states, $(q_L, q_R)$, on all grid faces. Its input and output data sizes in bytes are $B_X = D N_g b$ and $B_Y = 2 D N_f b$, respectively. The reconstruction slopes and limiter coefficients on each grid face are used only temporarily when evaluating the current face states and are discarded immediately afterward; hence, $B_W = 0$ under Assumption 2. Substituting these expressions into Eq.~(\ref{eq:k_lb}) yields

\begin{equation}
\underline{K}_{\mathrm{mod,recon}} = D r_g + 2 D r_f
\label{eq:k_mod_recon}
\end{equation}
\textbf{Example 2 (Riemann flux module):} Consider the individual module $(q_L, q_R) \rightarrow F$, which computes the interface normal fluxes from the left and right states on the grid faces. Both its inputs and outputs are defined on all $N_f$ grid faces, satisfying $B_X = 2 D N_f b$ and $B_Y = D N_f b$. The characteristic wave speeds and local intermediate states at the interface are used only transiently when evaluating the flux on the current face and are therefore excluded from global GPU memory, with $B_W = 0$. Substituting these expressions into Eqs.~(\ref{eq:k_lb}) and~(\ref{eq:grid_ratios}) yields

\begin{equation}
\underline{K}_{\mathrm{mod,flux}} = 3 D r_f = 3 D \left(3 + \frac{1}{n_x} + \frac{1}{n_y} + \frac{1}{n_z}\right)
\label{eq:k_mod_flux}
\end{equation}
When the grid is refined simultaneously in all three directions at a fixed aspect ratio, both $r_f \rightarrow 3$ and $r_g \rightarrow 1$ converge at a rate of $O(N^{-1/3})$. Consequently, the theoretical memory lower bounds of the two individual face modules in Examples 1 and 2 asymptotically approach $7D$ and $9D$, respectively.

\textbf{Example 3 (Full-step time integration): }Consider the explicit three-stage TVD-RK3 scheme~\cite{shu1988} as an example. The flow field at the beginning of the step contains $D$ conserved variables and $D_a$ auxiliary variables carried across substeps, yielding an input data size of $B_X = (D + D_a) N b$. The results at the end of the step are written into a separate flow field array of the same size, giving an output data size of $B_Y = (D + D_a) N b$. During time marching, the intermediate substep fields can reuse the storage allocated for the output data without allocating additional historical states. Together with $B_C/(Nb) \rightarrow 0$, substituting these relations into Eq.~(\ref{eq:k_lb}) yields the theoretical memory lower bound for a full time step:

\begin{equation}
\underline{K}_{\mathrm{step,TVD\text{-}RK3}} = 2(D + D_a)
\label{eq:k_step_rk3}
\end{equation}

When evaluating a specific solver, the corresponding quantitative memory lower bounds can be obtained simply by substituting the numbers of physical model variables, $(D, D_a)$, and the grid geometric ratios, $(r_g, r_f)$, into Eqs.~(\ref{eq:grid_ratios})--(\ref{eq:k_step_rk3}), as detailed in Section~\ref{sec:janc_arch}.

\subsection{Single-GPU memory efficiency and GPU-hour cost model}
\label{sec:efficiency_cost}
For a given numerical scheme, discretization order, physical model, grid family, and runtime configuration, let $M_{\mathrm{GPU,avail}}$ denote the free memory available on a single GPU after subtracting system and device background usage (the calibration procedure is detailed in Section~\ref{sec:protocol}). Using the theoretical memory lower bound $\underline{K}$ from Section~\ref{sec:lower_bound} (taken as either $\underline{K}_{\mathrm{mod}}$ or $\underline{K}_{\mathrm{step}}$ depending on the evaluation level), the theoretical minimum memory required for a problem of size $N$ is $M_{\mathrm{LB}}(N) = \underline{K}Nb$. This gives the theoretical maximum grid size that the GPU can hold under the ideal lower bound, namely $N_{\mathrm{LB,max}} = M_{\mathrm{GPU,avail}}/(\underline{K}b)$. Denoting by $N_{\mathrm{max}}$ the largest grid size that actually runs to completion on a single GPU under the prescribed interface rules and correctness criteria, we define the memory efficiency $\alpha$ as

\begin{equation}
\alpha = \frac{M_{\mathrm{LB}}(N_{\mathrm{max}})}{M_{\mathrm{GPU,avail}}} = \frac{N_{\mathrm{max}}}{N_{\mathrm{LB,max}}} = \frac{\underline{K}N_{\mathrm{max}}b}{M_{\mathrm{GPU,avail}}}
\label{eq:alpha}
\end{equation}
Physically, $\alpha$ is equivalent to the ratio of the maximum grid size actually computable on a single GPU to the theoretical limit, directly measuring the ability of a solver to convert physical memory capacity into effective problem size. Correspondingly, $1 - \alpha$ represents the fraction of available GPU memory that is not utilized effectively. Under the assumptions in Section~\ref{sec:assumptions}, $\alpha$ satisfies $0 < \alpha \le 1$ (typically expressed as a percentage), where a larger $\alpha$ indicates fuller memory utilization and less redundant storage. As $\alpha$ approaches 100\%, the code approaches the intrinsic storage lower bound of the algorithm, allowing a single GPU to accommodate a correspondingly larger grid size.

It should be noted that for any problem size $N$ below full capacity, one can certainly normalize the measured peak global memory usage $M_{\mathrm{peak}}(N)$ using Eq.~(\ref{eq:k_def}) into an actual storage coefficient per cell, $K_{\mathrm{peak}}(N) = M_{\mathrm{peak}}(N)/(Nb)$, and compare it directly against the theoretical lower bound $\underline{K}$ to check whether memory utilization remains stable across different grid sizes. However, in modern GPU programming frameworks that rely on automatic compilation and dynamic memory pools, memory usage measured on smaller grids may fluctuate with the grid size due to shifts in compiler optimization strategies, offering no guarantee of linear extrapolation to large-scale cases. As the grid continues to grow, the compiler may alter its operator fusion strategy and abruptly allocate a large number of temporary arrays, causing the program to run out of memory well before the full capacity is utilized. Therefore, in analogy to the standard practice of evaluating peak performance under saturated workloads in the Roofline model~\cite{williams2009}, the present study uniformly adopts $\alpha$, defined at the maximum computable grid size $N_{\mathrm{max}}$ on a single GPU, as the primary memory efficiency metric. This metric does not rely on internal profiling interfaces specific to any framework; it can be measured directly from the externally observable free memory and applied immediately to extrapolate multi-GPU scaling and computational cost.

Consider a target large-scale simulation containing $N_{\mathrm{target}}$ computational cells. On a homogeneous GPU cluster with balanced workloads across devices, the baseline estimate for the minimum number of GPUs required is

\begin{equation}
P_{\mathrm{min}} = \frac{N_{\mathrm{target}}}{N_{\mathrm{max}}} = \frac{\underline{K} N_{\mathrm{target}} b}{\alpha M_{\mathrm{GPU,avail}}}
\label{eq:p_min}
\end{equation}
In practical multi-GPU deployments, the actual number of GPUs allocated, $P$, must satisfy $P \ge \lceil P_{\mathrm{min}} \rceil$, with extra memory set aside for halo communication buffers and extra capacity to handle data exchange between GPUs.

To further quantify the computational time and computing resource cost, let $t_{\mathrm{step}}(N)$ denote the steady-state average wall-clock time per step on a single GPU for an arbitrary grid size $N$. The cell-update throughput on a single GPU is then defined as $v(N) = N / t_{\mathrm{step}}(N)$ (in cells/s), and the throughput at the maximum computable grid size, $v = v(N_{\mathrm{max}})$, is adopted as the baseline throughput of a single GPU at full load:

\begin{equation}
v = \frac{N_{\mathrm{max}}}{t_{\mathrm{step}}(N_{\mathrm{max}})}
\label{eq:throughput}
\end{equation}
Suppose the target simulation is solved in parallel on $P$ homogeneous GPUs, with an average of $N_{\mathrm{loc}} = N_{\mathrm{target}} / P$ cells assigned to each GPU, and let $t_{\mathrm{step}}^{\mathrm{multi}}$ be the average multi-GPU wall-clock time per step, including inter-GPU communication. Using the single-GPU step time at the same local grid size, $t_{\mathrm{step}}(N_{\mathrm{loc}})$, as the baseline, we define the multi-GPU parallel scaling efficiency $\eta(P)$ as

\begin{equation}
\eta(P) = \frac{t_{\mathrm{step}}(N_{\mathrm{loc}})}{t_{\mathrm{step}}^{\mathrm{multi}}}
\label{eq:eta_weak}
\end{equation}
This ratio purely reflects the parallel overhead introduced by inter-GPU communication and load imbalance.

Suppose the simulation must advance for $n_t$ consecutive time steps, giving a total wall-clock time of $T_{\mathrm{wall}} = n_t \, t_{\mathrm{step}}^{\mathrm{multi}}$. The total GPU-hour cost $C$ is defined as the product of the number of GPUs used and the total wall-clock time. Using $t_{\mathrm{step}}(N_{\mathrm{loc}}) = N_{\mathrm{loc}} / v(N_{\mathrm{loc}})$ together with Eqs.~(\ref{eq:p_min})--(\ref{eq:eta_weak}), when the simulation is deployed at full load with the minimum number of GPUs, the total GPU-hour cost can be expressed as

\begin{equation}
\begin{aligned}
C &= P T_{\mathrm{wall}} = \frac{N_{\mathrm{target}} \, n_t}{v \, \eta(P)}, \\
P &\ge P_{\mathrm{min}} = \frac{\underline{K} N_{\mathrm{target}} b}{\alpha M_{\mathrm{GPU,avail}}}
\end{aligned}
\label{eq:cost_model}
\end{equation}
All time quantities in Eq.~(\ref{eq:cost_model}) share the same unit; when measured in hours (h), $C$ gives the resource cost directly in GPU-hours ($\mathrm{GPU \cdot h}$).

Equation~(\ref{eq:cost_model}) clearly illustrates how memory efficiency $\alpha$ and single-GPU throughput $v$ jointly govern the cost of large-scale simulations. Under ideal conditions with no communication overhead ($\eta = 1$), the cell-update throughput determines the runtime for a fixed number of GPUs, whereas the memory efficiency $\alpha$ directly sets the minimum GPU threshold required to run the case through the constraint $P \ge P_{\mathrm{min}}$. Together, they define the reachable hardware boundary in the plane of GPU count and wall-clock time (see Section~\ref{sec:cost_eval}). In practical multi-GPU computing, the parallel scaling efficiency $\eta(P)$ degrades as more GPUs are used, especially when scaling across nodes. Consequently, a lower memory efficiency $\alpha$ requires a larger minimum GPU count $P_{\mathrm{min}}$, which incurs heavier inter-GPU communication and synchronization overhead and increases the total GPU-hour cost $C$. At the same time, for GPU solvers bound by memory bandwidth, optimizations that eliminate global temporary arrays to raise $\alpha$ often simultaneously reduce off-chip memory traffic and substantially improve the single-GPU throughput $v$, thereby lowering the total GPU-hour cost while also reducing the number of GPUs required.

\section{Illustrative solver and test setup}
\label{sec:setup}
\subsection{JANC solver architecture and theoretical lower bound evaluation}
\label{sec:janc_arch}
This study conducts illustrative evaluations using JANC, an in-house 3D compressible reacting flow GPU solver developed by our group. Extended from a previously published and open-source validated 2D version~\cite{wen2026}, JANC is designed for large-scale 3D hypersonic and compressible reacting flow simulations. Extending the solver to three dimensions substantially increases the grid size, making GPU memory capacity and the management of temporary storage across modules critical constraints that dictate hardware scale and computational cost. Accordingly, this section selects the complete solution workflow of JANC on a single-block 3D structured uniform Cartesian grid as the evaluation target.

JANC solves the 3D inviscid multicomponent reacting Euler equations, coupled with a 9-species, 19-step detailed gas-phase chemical mechanism~\cite{jachimowski1988,zhang2022} and the NASA7 thermophysical property model~\cite{mcbride1993}. In 3D Cartesian coordinates, the governing equations in conservative form are written as

\begin{equation}
\frac{\partial U}{\partial t} + \frac{\partial F_x}{\partial x} + \frac{\partial F_y}{\partial y} + \frac{\partial F_z}{\partial z} = S
\label{eq:euler_pde}
\end{equation}
where the vector of conserved variables is $U = (\rho, \rho u, \rho v, \rho w, \rho E, \rho Y_1, \dots, \rho Y_8)^{\mathrm{T}}$. The inviscid convective fluxes in the three coordinate directions, $F_x, F_y, F_z$, and the chemical source term, $S$, are given by

\begingroup\small
\setlength{\arraycolsep}{3pt}
\begin{equation}
\begin{aligned}
F_x &= \begin{pmatrix} \rho u \\ \rho u^2 + p \\ \rho u v \\ \rho u w \\ (\rho E + p) u \\ \rho u Y_1 \\ \vdots \\ \rho u Y_8 \end{pmatrix}, &
F_y &= \begin{pmatrix} \rho v \\ \rho u v \\ \rho v^2 + p \\ \rho v w \\ (\rho E + p) v \\ \rho v Y_1 \\ \vdots \\ \rho v Y_8 \end{pmatrix}, \\[4pt]
F_z &= \begin{pmatrix} \rho w \\ \rho u w \\ \rho v w \\ \rho w^2 + p \\ (\rho E + p) w \\ \rho w Y_1 \\ \vdots \\ \rho w Y_8 \end{pmatrix}, &
S &= \begin{pmatrix} 0 \\ 0 \\ 0 \\ 0 \\ 0 \\ \dot{\omega}_1 \\ \vdots \\ \dot{\omega}_8 \end{pmatrix}
\end{aligned}
\label{eq:flux_vec}
\end{equation}
\endgroup
Here, $\rho$, $(u, v, w)$, $p$, and $E$ denote the mixture density, the velocity components in the three coordinate directions, the static pressure, and the total specific energy including the enthalpy of formation of each species, respectively. $Y_{1:8}$ and $\dot{\omega}_{1:8}$ represent the mass fractions and net mass production rates of the first eight species, respectively, while the mass fraction of the ninth inert species ($\mathrm{N}_2$) is closed by the normalization condition $Y_9 = 1 - \sum_{k=1}^{8} Y_k$.

The governing equations are closed by the equation of state for a thermally perfect gas mixture and the NASA7 thermodynamic relations:

\begin{equation}
\begin{aligned}
p &= \rho R T, \qquad E = e + \frac{1}{2}\left(u^2 + v^2 + w^2\right), \\
e &= \sum_{k=1}^{9} Y_k h_k(T) - R T
\end{aligned}
\label{eq:eos_nasa7}
\end{equation}
where the mixture gas constant is $R = R_u \sum_{k=1}^{9} (Y_k / W_k)$, the specific heat at constant pressure is $c_p = \sum_{k=1}^{9} Y_k c_{p,k}(T)$, and the specific heat ratio is $\gamma = c_p / (c_p - R)$. Here, $R_u$ is the universal gas constant, $W_k$ is the molar mass of species $k$, and both the species specific enthalpy $h_k(T)$ and specific heat at constant pressure $c_{p,k}(T)$ are evaluated from the temperature $T$ using the NASA7 piecewise polynomials.

For the discretization and storage configuration, the baseline test case uses a single-block 3D uniform Cartesian grid padded with $n_g = 3$ layers of ghost cells in each direction. The flow field is stored densely in FP32, with $D = 1 + 3 + 1 + (9 - 1) = 13$ conserved variables explicitly advanced per cell, alongside a stored thermodynamic state vector $A = (\gamma, T)^{\mathrm{T}}$.

\begin{figure*}[tbp]
  \centering
  \includegraphics[width=0.95\textwidth]{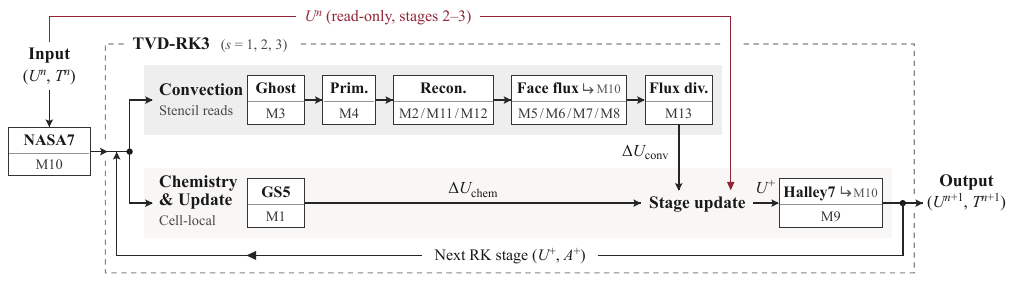}
  \caption{Module composition and data dependency workflow for a full time step of the 3D reacting flow solver JANC. The outer dashed box represents the three-stage TVD-RK3 time integration loop ($s = 1, 2, 3$, with single-stage explicit Euler corresponding to the special case $s = 1$), and the dark red path at the top indicates the read-only initial conserved variables $U^n$ required in stages 2 and 3. Within each substep, operations are partitioned by data dependency into the Convection region involving stencil reads across neighboring cells and the cell-local Chemistry \& Update region (comprising GS5, the stage update, and Halley7). The labels M1--M13 inside the boxes correspond to the individual evaluated modules in Section~\ref{sec:module_eff}, and the notation \nestedcall~M10 denotes nested calls to the shared NASA7 thermophysical property routine. The baseline 3D Euler configuration uses periodic ghost boundaries (M3), MUSCL reconstruction (M2), HLLC fluxes (M6), GS5 chemical integration (M1), TVD-RK3 time integration, and Halley7 temperature inversion (M9).}
  \label{fig:workflow}
\end{figure*}

As shown in Fig.~\ref{fig:workflow}, the 3D reacting flow core of JANC consists of 13 logical modules (M1--M13) and a stage-update operator, controlled by an explicit three-stage TVD-RK3 time-integration loop. At the start of each time step, the solver reads the initial conserved variables and temperature, $(U^n, T^n)$, and calls the shared thermophysical property routine NASA7 (M10). This routine evaluates mixture properties such as specific heat capacity, specific heat ratio, and enthalpy from NASA7 polynomials, and it is also called in a nested manner during face-flux evaluation and temperature inversion. Here, M10 computes $\gamma^n$ to form the initial auxiliary state $A^n = (\gamma^n, T^n)^{\mathrm{T}}$. Meanwhile, $U^n$ is kept as read-only throughout the step for the weighted updates in stages 2 and 3 (shown by the dark red path in Fig.~\ref{fig:workflow}).

Upon entering each RK substep ($s = 1, 2, 3$), operations are divided by data dependency into a convection region and a cell-local chemistry and update region, with the current substep state $(U, A)$ fed simultaneously into the upper convection branch and the lower chemistry branch. In the upper convection branch, operations require stencil reads across neighboring cells and follow a finite-volume Godunov workflow~\cite{godunov1959}, where five modules execute strictly in sequence and each output serves as the input to the next. First, boundary and ghost-cell padding (M3) adds three layers of ghost cells along each coordinate direction to supply boundary and neighborhood data. Conserved-to-primitive conversion (M4) then computes density, velocity components, static pressure, and species mass fractions from the padded fields. Next, spatial reconstruction (M2/M11/M12) computes the left and right states on all grid faces, supporting second-order MUSCL (M2, baseline)~\cite{vanleer1979}, first-order (M11), and fifth-order WENO5-JS (M12)~\cite{jiang1996} schemes. Godunov face-flux evaluation (M5--M8) subsequently computes the three-directional convective fluxes using HLL (M5)~\cite{harten1983}, HLLC (M6)~\cite{toro1994}, HLLC+ (M7)~\cite{shen2016}, or AUSMPW+ (M8)~\cite{kim2001}. Finally, flux divergence (M13) differences adjacent face fluxes in all three directions, sums them, and multiplies by the time step to obtain the cell-centered convective increment $\Delta U_{\mathrm{conv}}$.

In the lower chemistry and update region, all operations stay strictly within individual grid cells without reading neighbor data. In parallel with the convection branch, point-implicit chemical integration (GS5, M1) reads $(U, A)$, forms the local $8 \times 8$ reaction Jacobian for the 9-species, 19-step mechanism, and performs 5 Gauss--Seidel iterations~\cite{wen2026,bussing1988} to compute the chemical increment $\Delta U_{\mathrm{chem}}$. Once both increments are available, they merge at the stage update to advance the conserved variables. In stage 1, the solver evaluates $U^1 = U^n + \Delta U_{\mathrm{conv}} + \Delta U_{\mathrm{chem}}$ directly; in stages 2 and 3, it linearly combines $U^n$ with the advanced intermediate state using the TVD-RK3 weights to obtain $U^+$. Thermodynamic temperature inversion (Halley7, M9) then extracts specific internal energy and species mass fractions from $U^+$ and performs 7 Halley iterations~\cite{bateman1938}, using the previous stage's temperature as an initial guess, to update the auxiliary state $A^+ = (\gamma^+, T^+)^{\mathrm{T}}$. The updated state $(U^+, A^+)$ loops back into the next RK substep, and after three substeps the solver outputs the final flow field $(U^{n+1}, T^{n+1})$.

On the backend, JANC relies on JAX for top-level workflow orchestration, device memory management, and static compilation~\cite{frostig2018}, while allowing key computational stages to be replaced with native CUDA kernels during subsequent optimization. It should be noted that M1--M13 in Fig.~\ref{fig:workflow} are individual evaluated modules grouped by numerical function and do not correspond one-to-one with underlying GPU kernel launches. Under the pure JAX/XLA baseline path, automatic compilation splits a full time step into hundreds of fine-grained kernels~\cite{frostig2018,openxla2024}, materializing a large number of global arrays such as padded fields, face states, face fluxes, and intermediate chemical reaction fields between logical stages. Meanwhile, the two data access patterns distinguished in Fig.~\ref{fig:workflow}, namely stencil reads and cell-local computations, directly dictate the kernel partitioning and fusion boundaries for the operator fusion optimizations in Sections~\ref{sec:progressive_opt} and~\ref{sec:fusion_boundary}.

\begin{figure*}[tbp]
  \centering
  \includegraphics[width=0.95\textwidth]{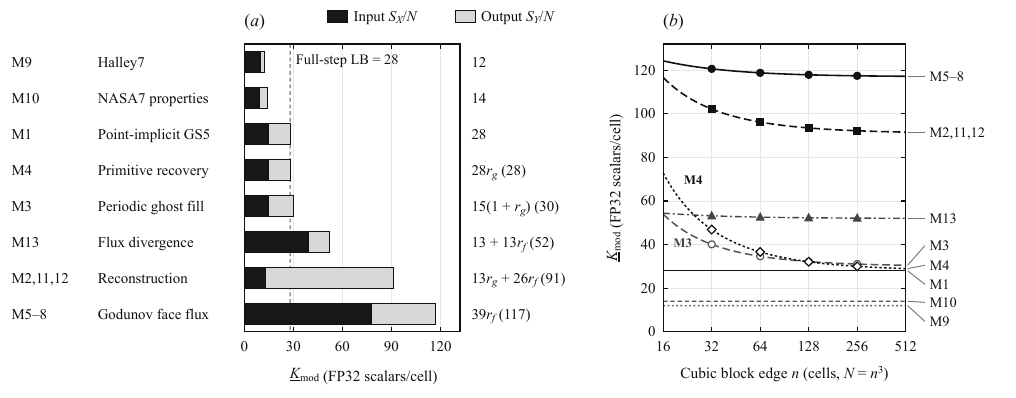}
  \caption{Module-level theoretical memory lower bounds $\underline{K}_{\mathrm{mod}}$ for the core modules of JANC (9-species, 19-step mechanism, measured in FP32 with $D = 13$). (\textit{a}) Breakdown of normalized input ($S_X/N$) and output ($S_Y/N$) storage for each module in the asymptotic limit ($r_g \rightarrow 1$, $r_f \rightarrow 3$), expressed in FP32 scalars/cell, with the vertical dashed line marking the full-step theoretical lower bound ($\underline{K}_{\mathrm{step}} = 28$). (\textit{b}) Convergence of $\underline{K}_{\mathrm{mod}}$ toward the asymptotic limit as the cubic block edge length is refined from $n = 16$ to $512$ ($N = n^3$). 
  See Table~\ref{tab:appA_modules} for the remaining module labels.}
  \label{fig:module_lb}
\end{figure*}

Substituting the variable dimensions of JANC into Eqs.~(\ref{eq:k_lb}), (\ref{eq:k_mod_recon}), and (\ref{eq:k_mod_flux}) from Section~\ref{sec:lower_bound} yields the module-level theoretical memory lower bounds $\underline{K}_{\mathrm{mod}}$ for the 13 core modules, as shown in Fig.~\ref{fig:module_lb} (see Table~\ref{tab:appA_modules} for the complete interface specifications of each module). As seen in Fig.~\ref{fig:module_lb}(\textit{a}), the theoretical memory lower bounds vary widely across modules depending on their interface definitions and data volumes. The thermodynamics and chemistry modules defined solely on grid cells (M9, M10, and M1), along with the boundary and primitive variable conversion modules (M4 and M3), have relatively low asymptotic lower bounds. In contrast, spatial reconstruction (M2, M11, and M12) and interface flux evaluation (M5--M8) exhibit much higher asymptotic lower bounds because their interfaces directly read and write data across all 3D grid faces ($r_f \rightarrow 3$). Moreover, the three reconstruction schemes share the same module-level theoretical lower bound because they all use three layers of ghost cells, while the four face flux schemes share the same lower bound owing to their identical input and output face array dimensions. Figure~\ref{fig:module_lb}(\textit{b}) further shows that as the cubic block edge length $n$ is refined from 16 to 512, the lower bounds of purely cell-based modules remain constant, whereas modules involving ghost cells or grid faces converge toward their respective asymptotic limits as $r_g \rightarrow 1$ and $r_f \rightarrow 3$. It should be noted that $\underline{K}_{\mathrm{mod}}$ in Fig.~\ref{fig:module_lb} characterizes only the intrinsic storage requirements dictated by each module's mathematical interface and does not reflect the quality of a specific code implementation. The actual implementation efficiency of each module will be examined further in Section~\ref{sec:module_eff} alongside measured single-GPU capacities.

\subsection{Hardware platform and evaluation protocol}
\label{sec:protocol}
All experiments are conducted on a single NVIDIA Tesla V100-SXM2-16GB GPU (Volta architecture, compute capability 7.0, `sm\_70`). The device is nominally equipped with 5,120 CUDA cores, 16 GiB of HBM2 memory, a theoretical bandwidth of 900 GB/s, and a peak FP32 compute performance of 15.7 TFLOP/s~\cite{nvidia_v100_2017}. After deducting approximately 251.1 MiB of device background overhead, the calibrated baseline for available free GPU memory is $M_{\mathrm{GPU,avail}} \approx 15.755\ \mathrm{GiB}$. Under default clock settings, standalone Roofline microbenchmarks measure an achievable FP32 FMA compute ceiling of 13.25 TFLOP/s and an HBM2 copy and streaming bandwidth of 792.0--829.9 GB/s.

The software environment consists of Python 3.10.12, NVIDIA driver 550.163.01, and version 0.6.2 of `jax`, `jaxlib`, and `jax-cuda12-plugin` (using the PJRT CUDA backend). Host thread parameters are fixed to eliminate multithreading interference, and all computations are executed in FP32 single precision.

The experiments compare two compilation paths side by side. The pure JAX/XLA path statically compiles the computation into executable HLO for each grid size, enabling automatic fusion and memory reuse while extracting the statically planned byte counts for parameters, outputs, temporary workspaces, and aliased buffers~\cite{openxla2024}. The native CUDA FFI path compiles native CUBIN kernels via NVRTC 12.9.86 and injects them into the computation graph through a g++ -o3 FFI bridge. To ensure strict numerical consistency, fast-math and fused multiply-add (FMA) optimizations are uniformly disabled when compiling all native CUDA kernels.

Performance evaluation spans two levels: individual modules and full time steps. For individual module testing, each target module listed in Table~\ref{tab:appA_modules} is extracted from the solver and encapsulated as a standalone test harness. Read-only flow-field data of a given grid size are supplied according to the interface specification, and the computed results must be written completely into separate output arrays, thereby isolating and verifying whether the module's own implementation allocates redundant global temporary buffers. For full-step testing, all computational modules and substeps are chained in their solution order, taking the initial flow field as read-only input and the final flow field as separate output to conduct an end-to-end evaluation of the overall memory footprint and time-marching performance under multi-module chaining and kernel fusion.

For both test levels, the maximum single-GPU grid size is determined along the sequence $N = (8k)^3$ using exponential doubling followed by binary search. To eliminate interference from residual framework memory pools and memory fragmentation, each candidate grid size is evaluated in a freshly restarted, isolated process. Synthetic flow fields are constructed directly as inputs under the physical constraints of positive density, pressure, and temperature, together with normalized species mass fractions. After verifying that the computed results are physically valid and strictly satisfy the interface requirements of read-only inputs and separately allocated outputs, the largest grid size that consistently passes multiple verification runs is recorded as $N_{\mathrm{max}}$.

Steady-state timing is performed after pre-loading the input data into GPU memory, completing sufficient warm-up runs, and ensuring the GPU has finished all prior work. Within each run, multiple consecutive invocations or time steps are executed to obtain the median per-step time, and the median of medians across multiple independent runs is taken as the execution time $t_{\mathrm{exec}}$. From this, the cell-update throughput $v$ is computed via Eq.~(\ref{eq:throughput}), along with the effective interface bandwidth $BW_{\mathrm{IO}} = M_{\mathrm{LB}}(N) / (10^9 t_{\mathrm{exec}})$, where $M_{\mathrm{LB}}(N)$ is substituted with the respective theoretical memory lower bound in bytes for either an individual module or a full time step.

Roofline profiling~\cite{williams2009,yang2020} is performed separately from the capacity search on a fixed $112 \times 64 \times 256$ grid, using hardware performance counters to measure HBM memory traffic $B_{\mathrm{HBM}}$ and floating-point operations $W_{\mathrm{FLOP}}$. When calculating the measured compute performance and bandwidth, individual modules and single fused kernels are timed using active GPU kernel time $t_{\mathrm{GPU}}$, whereas full time steps are timed using synchronized wall-clock time without profiling overhead so as to fully capture the end-to-end scheduling latency of chaining multiple kernels.

Physical validation uses the same periodic boundary conditions and chemical reaction mechanism, covering four benchmark cases: 0D constant-volume ignition~\cite{jachimowski1988}, 1D entropy wave advection~\cite{jiang1996}, a high-Mach pure-nitrogen shock tube~\cite{sod1978,toro2009}, and a self-sustained ZND detonation~\cite{jachimowski1988,lee2008}. All seven versions agree with the reference solutions across the four benchmarks, verifying stiff integration and temperature inversion, spatial convergence, strong discontinuity capturing, and full reacting-flow coupling, respectively. The native fused versions are bitwise identical in both conserved variables and temperature, and their normalized $L_2$ differences relative to the pure JAX baseline over both the full domain and the reaction zone are $10^{-6}\text{--}10^{-5}$, consistent with FP32 rounding error~\cite{goldberg1991}. Initial and boundary conditions, quantitative errors, and isotropy checks are provided in \ref{app:verification}.

\section{Memory diagnostics, optimization, and cost analysis}
\label{sec:experiments}
\subsection{Single-GPU memory efficiency analysis of individual modules}
\label{sec:module_eff}
\begin{figure*}[tbp]
  \centering
  \includegraphics[width=0.95\textwidth]{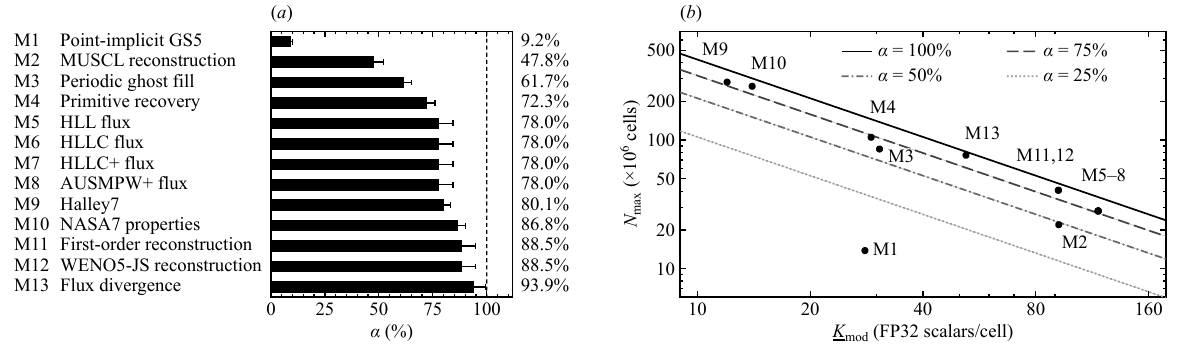}
  \caption{Single-GPU memory efficiency and maximum grid size of the 13 individual modules (M1--M13) on a Tesla V100-SXM2-16GB (FP32, available memory baseline $M_{\mathrm{GPU,avail}} \approx 15.755\ \mathrm{GiB}$). (\textit{a}) Horizontal bar chart sorted in ascending order of single-GPU memory efficiency $\alpha$ (\%), where the right end of each black bar corresponds to the maximum verified grid size $N_{\mathrm{max}}$, the rightward error bar indicates the efficiency upper bound derived from the smallest out-of-memory grid size $N_{\mathrm{fail}}$, and the vertical dashed line marks the 100\% physical ceiling. (\textit{b}) Log--log relationship between the theoretical lower bound $\underline{K}_{\mathrm{mod}}$ and the measured maximum grid size $N_{\mathrm{max}}$ ($\times 10^6$ cells), where diagonal lines with a slope of $-1$ represent iso-efficiency contours from 25\% to 100\% (the solid 100\% line denotes the physical ceiling). The four face flux schemes (M5--M8) and the first-order/WENO5-JS reconstruction schemes (M11 and M12) overlap within their respective groups owing to identical interface lower bounds and measured efficiencies.}
  \label{fig:module_eff}
\end{figure*}

The maximum grid sizes and memory efficiencies of the 13 individual modules in Table~\ref{tab:appA_modules}, measured following the evaluation protocol in Section~\ref{sec:protocol}, are summarized in Fig.~\ref{fig:module_eff}. Taking the base-10 logarithm of both sides of Eq.~(\ref{eq:alpha}) and rearranging gives

\begin{equation}
\log_{10} N_{\mathrm{max}} = -\log_{10} \underline{K}_{\mathrm{mod}} + \log_{10}\left(\frac{\alpha M_{\mathrm{GPU,avail}}}{b}\right)
\label{eq:log_nmax}
\end{equation}
Consequently, a constant single-GPU memory efficiency $\alpha$ corresponds to a straight line with a slope of $-1$ on the log--log plane, with the 100\% line in the upper right forming the physical capacity ceiling. Larger horizontal values correspond to larger intrinsic data volumes required by the module's mathematical interface; smaller vertical values correspond to greater redundant storage from the implementation.

As clearly shown in Fig.~\ref{fig:module_eff}, the memory efficiencies of the 13 individual modules vary substantially, with some achieving high efficiency and others remaining very low. Specifically, flux divergence (M13), first-order and WENO5-JS spatial reconstruction (M11 and M12), Halley7 temperature inversion and NASA7 properties (M9 and M10), the four Godunov face flux schemes (M5--M8), and conserved-to-primitive conversion (M4) all achieve high single-GPU memory efficiencies of 72\%--94\%, introducing no significant implementation redundancy.

In contrast, Fig.~\ref{fig:module_eff} clearly exposes two modules with markedly low memory efficiencies: the point-implicit chemical source module M1 (GS5) and the second-order MUSCL spatial reconstruction module M2. Their anomalous behavior is immediately apparent from the figure: in Fig.~\ref{fig:module_eff}(\textit{a}), the memory efficiencies of M1 and M2 lag far behind the remaining modules clustered at 72\%--94\%, and in the log--log plot of Fig.~\ref{fig:module_eff}(\textit{b}), they fall below the 25\% and 50\% iso-efficiency lines, respectively. Specifically, although M1 has an interface theoretical lower bound of only 28, its memory efficiency $\alpha$ drops to just 9.2\%, limiting a single GPU to slightly over ten million cells and consuming more than ten times the theoretically required memory. M2 shares the exact same interface theoretical lower bound ($13 r_g + 26 r_f$) as first-order reconstruction (M11) and fifth-order WENO5-JS (M12); however, although M2 has a narrower stencil, its efficiency is only 47.8\%, much lower than the 88.5\% of M11 and M12. As a result, its maximum single-GPU grid size is nearly half that of the fifth-order scheme.

The markedly low memory efficiencies prompted a closer inspection of the code implementations of these two modules, enabling us to pinpoint the specific sources of redundancy. Tracing back to the pure JAX baseline implementation (V0) of JANC, we found that for M1, although point-implicit chemical integration mathematically depends solely on cell-local data, the vectorized formulation expands each cell's elementary reaction rates, derivatives, $8 \times 8$ local Jacobian matrices, and multi-iteration intermediate quantities into full-domain 3D arrays allocated in global memory, causing memory consumption to multiply. For M2, the pure JAX source code employs explicit six-branch slicing across the three coordinate directions combined with slope limiters; on large grids, this makes XLA's automatic fusion less effective, forcing intermediate difference and limiter arrays that should be resolved on-chip to be additionally materialized in global memory and causing premature out-of-memory failures on a single GPU. Consequently, both M1 and M2 present a clear need for single-module memory optimization.

It should be noted that the sources of redundancy identified above are specific to the implementation of JANC V0, as mechanisms of implementation redundancy and optimization strategies vary across CFD codes depending on the framework and coding style. The core value of the module-level memory efficiency $\alpha$ lies in providing a quantitative metric that guides researchers to rapidly pinpoint inefficient modules. Given that a full time step is formed by chaining a sequence of modules, M1 and M2 are likely to become the primary bottlenecks constraining full-step capacity; accordingly, the following section conducts a full-step memory efficiency diagnosis.

\subsection{Full-step memory efficiency analysis}
\label{sec:fullstep_eff}
\begin{figure*}[tbp]
  \centering
  \includegraphics[width=0.95\textwidth]{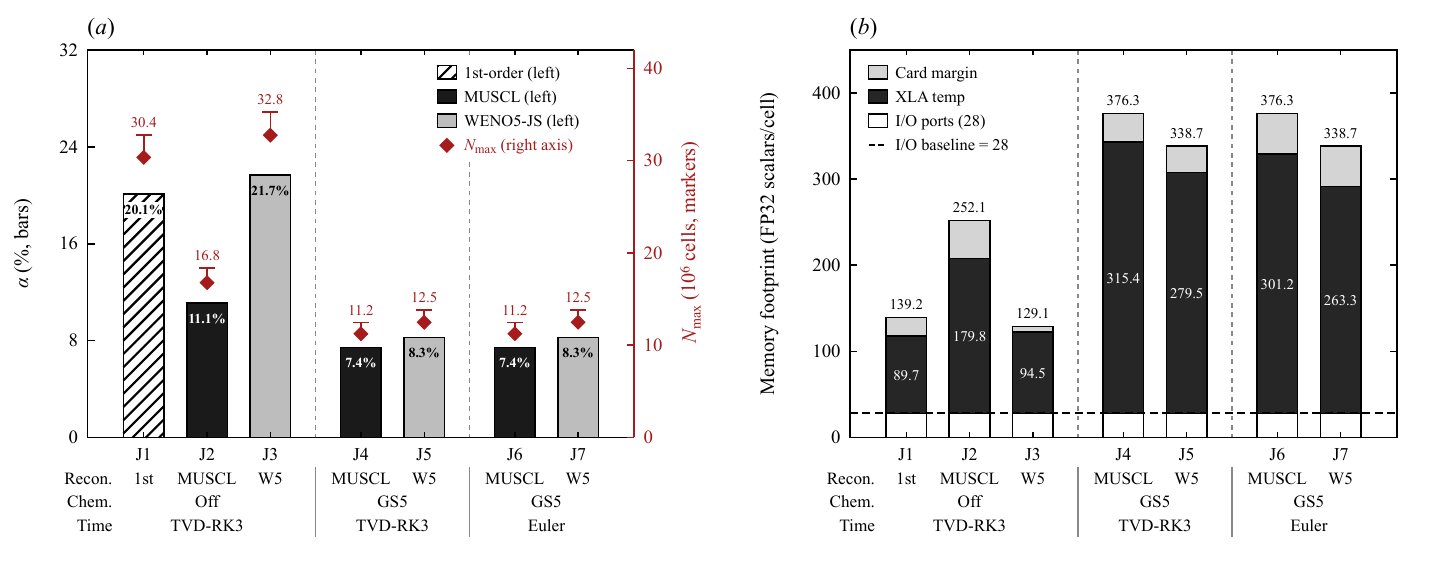}
  \caption{Configurations, memory efficiency, and per-cell memory footprint breakdown of the full-step test cases (J1--J7) under the pure JAX baseline. All cases share modules M3, M4, M6, M13, and M9; the three rows along the horizontal axis indicate the spatial reconstruction scheme (Recon.: first-order 1st, MUSCL, and WENO5-JS abbreviated as W5), chemistry (Chem.: Off and GS5), and time integration (Time: TVD-RK3 and Euler). (\textit{a}) Single-GPU memory efficiency $\alpha$ evaluated against the full-step lower bound ($\underline{K}_{\mathrm{step}} = 28$, bars, left axis) and maximum grid size $N_{\mathrm{max}}$ (red diamonds with out-of-memory upper-bound bars, right axis). (\textit{b}) Per-cell memory footprint breakdown (FP32 scalars/cell), stacked from bottom to top as I/O ports (dashed line indicating the baseline of 28 FP32 scalars/cell), XLA temporary workspace (XLA temp), and card margin.}
  \label{fig:fullstep_baseline}
\end{figure*}

On the same V100 platform under the pure JAX path, cases J1--J7 share the periodic boundary (M3), conserved-to-primitive conversion (M4), HLLC face flux (M6), flux divergence (M13), and Halley7 temperature inversion (M9) modules. Seven full-step test cases are constructed by combining different spatial reconstruction schemes, chemical source toggles, and time-integration methods, with their configurations and measured results summarized in Fig.~\ref{fig:fullstep_baseline}.

Figure~\ref{fig:fullstep_baseline}(\textit{a}) shows the memory efficiency $\alpha$ and maximum single-GPU grid size $N_{\mathrm{max}}$ for the seven full-step test cases under the pure JAX baseline. Overall, the memory efficiency of all cases remains below 30\%. With the chemical source term disabled (J1--J3), the first-order (J1) and fifth-order WENO5-JS (J3) schemes achieve memory efficiencies of 20.1\% and 21.7\%, respectively, whereas switching to second-order MUSCL (J2) causes the efficiency to drop sharply to 11.1\%, reducing the single-GPU capacity by nearly half. When the point-implicit GS5 integration are enabled (J4 and J5), the memory efficiency drops further to 7.4\% and 8.3\%, and the capacity gap between different spatial reconstruction schemes narrows substantially. Furthermore, comparing the reacting TVD-RK3 cases (J4 and J5) with the single-stage explicit Euler cases (J6 and J7) shows that even after eliminating cross-substep historical states, the Euler cases exhibit the exact same memory efficiency and maximum grid size as TVD-RK3, indicating that cross-substep state storage in high-order explicit time integration is not a memory bottleneck.

To diagnose the root cause of this generally low full-step memory efficiency, Fig.~\ref{fig:fullstep_baseline}(\textit{b}) further breaks down the per-cell memory composition of each case. Across all cases, the global temporary workspace (XLA temp) consumes several to more than ten times the full-step state baseline, directly depressing memory efficiency. Specifically, switching to MUSCL under non-reacting conditions (J2) causes XLA temp to surge from 89.7--94.5 to 179.8 FP32 scalars/cell in J1--J3. Enabling GS5 chemistry (J4 and J5) drives XLA temp up to 315.4 and 279.5 FP32 scalars/cell, dominating the footprint and overshadowing the storage differences among spatial reconstruction schemes. Even in the single-stage Euler cases (J6 and J7), XLA temp decreases only slightly to 301.2 and 263.3, leaving peak occupancy still governed by the chemical computation within a single substep. These results support the module-level diagnosis in Section~\ref{sec:module_eff}, confirming that the internal implementation redundancy of M2 (MUSCL) and M1 (GS5) successively become the dominant bottlenecks constraining single-GPU capacity once chained into a full time step.

At the same time, Fig.~\ref{fig:fullstep_baseline}(\textit{b}) reveals that even in J1 and J3, which exclude chemistry and consist solely of highly efficient individual modules, 89.7--94.5 FP32 scalars/cell of XLA temp still remain during full-step execution. This indicates that when modules execute sequentially as separate stages, intermediate fields passed between them (such as padded flow fields, primitive variables, and three-directional interface states and face fluxes) must still be allocated as full-domain arrays in global memory. Automatic compilation in high-level tensor frameworks struggles to completely eliminate these allocations across complex multidimensional stencils and multi-stage dataflows, supporting the analysis in Section~\ref{sec:lower_bound} regarding the discrepancy between module-level and full-step memory requirements.

\subsection{Memory-efficiency-guided progressive optimization and Roofline performance analysis}
\label{sec:progressive_opt}
\begin{figure*}[tbp]
  \centering
  \includegraphics[width=0.98\textwidth]{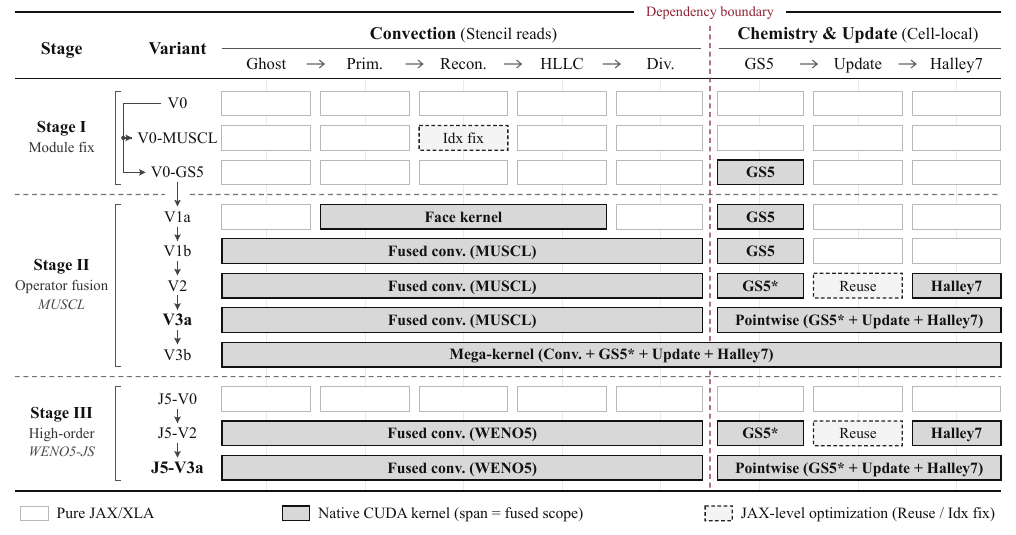}
  \caption{Three-stage progressive optimization and operator fusion lineage of the JANC reacting flow solver. Horizontally, the diagram adopts the dependency partitioning from Fig.~\ref{fig:workflow}, dividing the workflow into the Convection region (left) and the Chemistry \& Update region (right). The dark red dashed line (Dependency boundary) separates stencil reads from cell-local computations: the left side requires accessing data from neighboring cells, whereas the right side reads and writes only cell-local data. White boxes denote pure JAX/XLA implementations, solid gray boxes denote native CUDA kernels, and dashed boxes denote JAX-level optimizations (where Idx fix represents the slice-indexing correction for reconstruction, and Reuse denotes cross-RK-substep workspace and stage-state reuse achieved by XLA after interface simplification). GS5* denotes a compact chemistry kernel that preserves the algorithm and iteration order while adopting a structure-of-arrays (SoA) layout, a single temperature input, and a scalar time step.}
  \label{fig:fusion_lineage}
\end{figure*}

Based on the diagnostic findings above, we design a three-stage end-to-end optimization and fusion workflow, as illustrated in Fig.~\ref{fig:fusion_lineage}, while strictly adhering to the full-step storage constraints established in Section~\ref{sec:framework}.

Figure~\ref{fig:fusion_lineage} illustrates the complete progression across stages and the operator fusion workflow. First, Stage I follows the module-level diagnostic logic from Section~\ref{sec:fullstep_eff} to fix the memory-inefficient MUSCL and GS5 modules: V0-MUSCL corrects only the reconstruction slice indexing for M2, whereas V0-GS5 localizes the point-implicit chemical integration for M1 into a cell-local native CUDA kernel. These two variants independently evaluate the memory gains from intra-module optimization.

To further eliminate global intermediate fields between modules, Stage II introduces a cross-module operator fusion strategy. When adjacent computational stages reside in separate kernels, upstream results must first be written to global memory and then read back by downstream stages; once merged into a single kernel, intermediate data can remain in on-chip registers to be consumed and discarded immediately, avoiding global array allocations~\cite{wahib2014,ragankelley2013}. As indicated by Fig.~\ref{fig:workflow}, aside from the read-only initial input $(U^n, T^n)$ and the final output $(U^{n+1}, T^{n+1})$, all intermediate fields passed between stages within a substep can theoretically be converted into on-chip transient quantities. To determine the optimal fusion scope on actual hardware, Stage II builds upon V0-GS5 and progressively expands the fusion span along the dataflow until the entire substep is merged into a single kernel.

First, within the convection branch, we construct the face-flux kernel V1a by merging conserved-to-primitive conversion (M4), MUSCL reconstruction (M2), and HLLC flux evaluation (M6). This converts the padded primitive variable field $q_g$, reconstruction slopes, three-directional left and right interface states $(q_L, q_R)$, and NASA7 interface thermophysical properties and wave speeds into on-chip transient quantities, leaving only the three-directional face fluxes $F$ to be written out by the kernel. Next, we construct the fully fused convection kernel V1b by further incorporating periodic ghost-cell filling (M3) and flux divergence (M13). On the input side, neighboring cells are read directly inside the kernel via periodic index addressing, eliminating the three-layer padded ghost fields $(U_g, A_g)$. On the output side, the face fluxes $F$ computed on-chip are directly accumulated into the flux differences, completely eliminating the global face-flux arrays and writing only the convective increment $\Delta U_{\mathrm{conv}}$ to global memory. Building on this, V2 removes the remaining pure JAX stages on the right-hand side to establish a four-kernel-per-substep baseline. The native temperature inversion kernel Halley7 (M9) resolves specific internal energy, species extraction, and the thermophysical properties and intermediate temperatures across all seven iterations entirely on-chip. Meanwhile, the compact chemistry kernel GS5* (M1) adopts a structure-of-arrays (SoA) layout, a single temperature input, and a scalar time step, eliminating layout-transposition buffers, the full-domain $\Delta t$ array, and the full-domain specific heat ratio $\gamma$ field previously maintained across stages. Together with the simplified interfaces, this enables XLA to achieve cross-RK-substep workspace and stage-state reuse.

Building on V2 to deepen the fusion, V3a stops at the boundary between stencil reads and cell-local computations (the dark red dashed line), merging the cell-local stages on the right (GS5*, stage-weighted update, and Halley7) into a single pointwise kernel (Pointwise) to form a decoupled two-kernel-per-substep scheme. Under this design, the chemical increment $\Delta U_{\mathrm{chem}}$ generated by M1 is completely converted into an on-chip transient quantity, and the updated conserved state $U^{+}$ computed by the stage-weighted update remains directly in registers for immediate extraction of specific internal energy and species mass fractions during thermodynamic temperature inversion. Furthermore, the global barrier between the two kernels allows internal stage fields to be safely overwritten and eliminates the temporary temperature workspace passed across stages, leaving the convective increment $\Delta U_{\mathrm{conv}}$ as the sole global intermediate fields between kernels. By contrast, V3b crosses this boundary to merge all eight stages into a single mega-kernel, converting the last remaining convective increment $\Delta U_{\mathrm{conv}}$ into an on-chip transient quantity fed directly into the stage update, thereby fully defining the capacity and performance boundaries of operator fusion.

Building on this, Stage III replaces the spatial reconstruction with fifth-order WENO5-JS (baseline J5-V0) and follows the same progression to construct the full-workflow fused reference version J5-V2 and the decoupled two-kernel version J5-V3a, in order to examine and verify the memory efficiency and speedup achieved when extending these optimization strategies to high-order spatial schemes.

\begin{figure*}[tbp]
  \centering
  \includegraphics[width=0.95\textwidth]{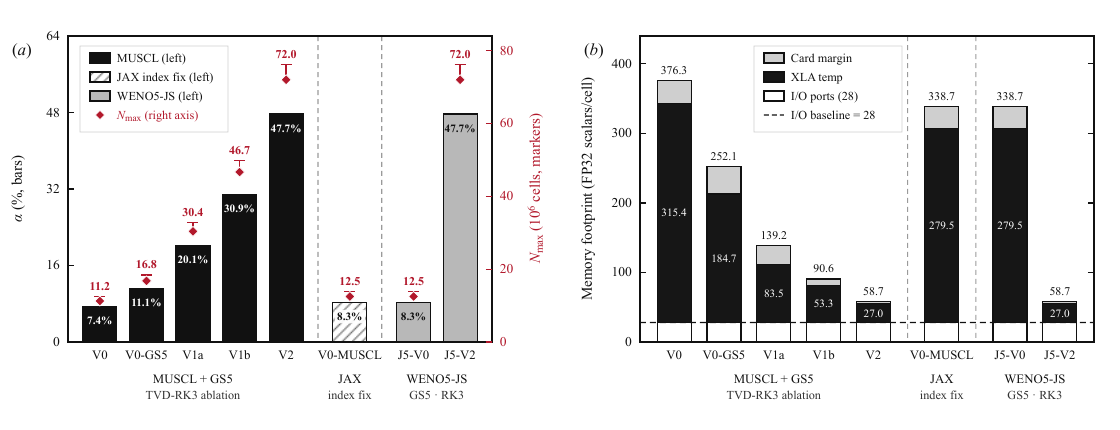}
  \caption{Single-GPU memory efficiency and footprint breakdown of the Stage I--III ablation sequence (MUSCL family V0--V2, index-fix control V0-MUSCL, and WENO5-JS family J5-V0/J5-V2) on a Tesla V100 (FP32). (\textit{a}) Single-GPU memory efficiency $\alpha$ evaluated against the full-step lower bound ($\underline{K}_{\mathrm{step}} = 28$; bars, left axis; black, hatched, and gray bars correspond to MUSCL, the JAX index fix, and WENO5-JS, respectively) and maximum grid size $N_{\mathrm{max}}$ (red diamonds with out-of-memory upper-bound bars, right axis). (\textit{b}) Three-layer stacked breakdown of the per-cell memory footprint (FP32 scalars/cell) normalized by the maximum computable grid size, ordered from bottom to top as I/O ports (dashed line indicating the baseline of 28 FP32 scalars/cell), XLA global temporary workspace (XLA temp), and card margin.}
  \label{fig:stage12_ablation}
\end{figure*}

Figure~\ref{fig:stage12_ablation} presents the memory efficiency $\alpha$, maximum single-GPU grid size $N_{\mathrm{max}}$, and per-cell memory footprint breakdown for Stage I, the first half of Stage II (V0 through V2), and the corresponding Stage III variants (J5-V0 through J5-V2). In the single-module fixes of Stage I, compared with the pure JAX baseline V0, V0-MUSCL (which only corrects the MUSCL slice indexing) yields very limited capacity improvement, with memory efficiency and maximum single-GPU grid size increasing only marginally. Although V0-GS5 raises both metrics simultaneously to 1.5 times the baseline, the overall level remains low. As shown in Fig.~\ref{fig:stage12_ablation}(\textit{b}), this is because the global temporary workspace (XLA temp) of the baseline V0 reaches 315.4 FP32 scalars/cell and overwhelmingly dominates the footprint. V0-MUSCL eliminates only about one-tenth of this redundant reconstruction storage while leaving the massive temporary fields generated by the chemistry module untouched. While V0-GS5 cuts XLA temp by more than 40\%, the unfused convection path still leaves over 180 FP32 scalars/cell of residual temporary storage, continuing to suppress single-GPU capacity and directly confirming that fixing individual inefficient modules alone cannot fundamentally eliminate the accumulation of intermediate fields.

Upon entering Stage II and advancing cross-module operator fusion, both the single-GPU memory efficiency and the maximum grid size continue to improve. First, V1a, which introduces the face-flux kernel, nearly doubles both metrics relative to V0-GS5. As shown in Fig.~\ref{fig:stage12_ablation}(\textit{b}), this is because converting the padded primitive variables and the three-directional left and right interface states $(q_L, q_R)$ into on-chip transient quantities cuts XLA temp by more than half. Building on this, V1b, which introduces the fully fused convection kernel, expands both metrics by more than 50\%, corresponding in Fig.~\ref{fig:stage12_ablation}(\textit{b}) to a further reduction of over one-third in XLA temp after eliminating the three-directional face fluxes $F$. Subsequently, V2 eliminates the remaining pure JAX stages through the native thermodynamic temperature inversion kernel, the compact chemistry kernel GS5*, and cross-substep workspace reuse. This reduces XLA temp by nearly half again to 27.0 FP32 scalars/cell (a cumulative reduction of 91.4\%), dropping below the full-step lower bound ($\underline{K}_{\mathrm{step}} = 28$) for the first time and restoring single-GPU memory to a well-balanced structure dominated by physical state variables. Correspondingly, the memory efficiency jumps to 47.7\%, and the maximum single-GPU grid size reaches $72.0 \times 10^6$ cells, more than six times that of the V0 baseline. When extended to fifth-order WENO5-JS in Stage III, J5-V2 similarly compresses XLA temp from nearly 280 FP32 scalars/cell in the J5-V0 baseline down to 27.0, achieving the exact same memory efficiency (47.7\%) and maximum capacity ($72.0 \times 10^6$ cells) as the second-order V2.

\begin{figure*}[tbp]
  \centering
  \includegraphics[width=0.95\textwidth]{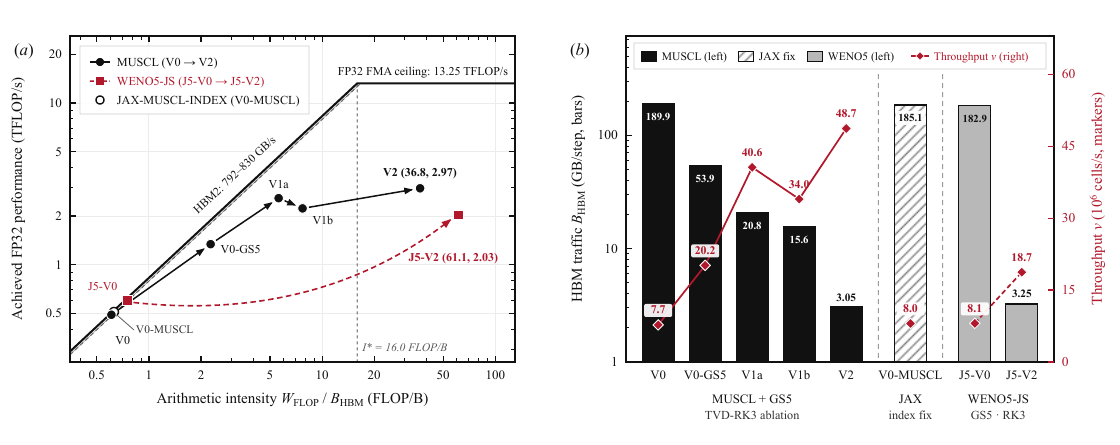}
  \caption{Roofline profiling and steady-state throughput evolution of the reacting TVD-RK3 variants on a fixed 3D grid ($112 \times 64 \times 256$, FP32) on a Tesla V100. (\textit{a}) Log--log Roofline plot with arithmetic intensity $W_{\mathrm{FLOP}} / B_{\mathrm{HBM}}$ (FLOP/B) on the horizontal axis and measured full-step FP32 performance (TFLOP/s) on the vertical axis; the roofline envelope indicates the measured HBM2 bandwidth (792--830 GB/s) and the FP32 FMA compute ceiling (13.25 TFLOP/s), and the vertical dashed line marks the ridge point $I^* = 16.0\ \mathrm{FLOP/B}$. Black solid lines with circles, red dashed lines with squares, and the open circle correspond to the trajectories of MUSCL ($\mathrm{V0} \to \mathrm{V2}$), WENO5-JS ($\mathrm{J5\text{-}V0} \to \mathrm{J5\text{-}V2}$), and V0-MUSCL, respectively. (\textit{b}) Per-step HBM traffic $B_{\mathrm{HBM}}$ (logarithmic bars, left axis, GB/step) and steady-state cell-update throughput $v$ (red diamond line, right axis, $10^6$ cells/s).}
  \label{fig:roofline}
\end{figure*}

The Roofline profiling and steady-state throughput measurements in Fig.~\ref{fig:roofline} further confirm that the optimization process described above not only avoids any speed penalty, but also substantially improves the computational throughput of the solver. Prior to optimization, V0, V0-MUSCL, and J5-V0 repeatedly read and write massive intermediate flow-field and chemistry arrays at every step, resulting in per-step HBM data traffic of 180--190 GB. Consequently, they operate tightly along the memory-bandwidth slope in the Roofline plot, achieving less than one-twentieth of the hardware peak compute performance and a steady-state throughput of only about $8 \times 10^6$ cells/s. After localization and full-workflow fusion into V2 and J5-V2, the per-step HBM traffic drops sharply to approximately 3 GB, pushing the solver past the Roofline ridge point into the compute-bound regime and increasing measured compute performance to 4--6 times that of the baseline: MUSCL throughput increases by more than sixfold to $48.7 \times 10^6$ cells/s, while WENO5-JS achieves a more than twofold speedup to $18.7 \times 10^6$ cells/s.

Operator fusion also reveals two key numerical-hardware coupling behaviors. First, in progressing from V1a to V1b, although the fully fused convection kernel further compresses per-step HBM traffic and shifts arithmetic intensity to the right, both the measured compute performance and throughput experience a slight dip. This reflects that coarser-grained cross-operator fusion can temporarily reduce speed by introducing local recomputation or increasing register pressure; only when V2 completes end-to-end integration, further reducing residual HBM traffic from 15.6 GB to 3.05 GB, does throughput reach the highest value in this sequence. Second, in the baseline state (V0 and J5-V0), the second-order and fifth-order schemes exhibit nearly identical computational speeds, indicating that severe memory-bandwidth limitations mask the differences in computational workload between discretization schemes. Once the bandwidth bottleneck is lifted (V2 and J5-V2), their per-step memory access volumes converge, exposing the computational overhead of the wider stencil and nonlinear weights in fifth-order WENO5-JS as a higher arithmetic intensity.

\subsection{Analysis of operator fusion boundaries}
\label{sec:fusion_boundary}
Although V2 and J5-V2 have substantially reduced global temporary memory, each RK substep still requires sequentially launching four separate kernels for the convective increment, chemical source term, RK weighted update, and temperature inversion. Consequently, full-domain arrays such as the convective increment and chemical increment must still be stored in global memory between kernel launches. To further investigate whether operator fusion can compress memory even further and to identify the optimal fusion boundary, we build upon Fig.~\ref{fig:fusion_lineage} (Stages II and III) to construct two schemes with broader fusion scopes.

The first category is the two-kernel scheme (V3a and J5-V3a), which partitions each substep into two sequential kernels according to its data access characteristics: the first kernel performs the entire convective discretization and outputs the convective increment $\Delta U_{\mathrm{conv}}$, while the second kernel merges the chemical source term (GS5*), RK weighted update, and temperature inversion into a single execution. This partitioning directly mirrors the computational characteristics of CFD discretization: convective calculations must read flow-field values from neighboring cells, whereas chemical reactions, time integration, and temperature inversion rely exclusively on data from the current cell itself. Because the GPU launches the second kernel only after the first kernel has completely finished, all cells have already completed reading the old values of their neighbors. Consequently, the second kernel can directly read $\Delta U_{\mathrm{conv}}$ and perform chemical integration, conserved-variable updates, and temperature inversion consecutively on-chip. This not only eliminates the global chemical increment array, but also allows the second and third substeps to overwrite and update the intermediate flow-field array in place (after the first substep preserves the initial flow field and writes to the intermediate array), removing the need for additional temporary buffers.

The second category is the single-kernel fully fused scheme (V3b), which attempts to merge all of the above computations into a single kernel in order to eliminate even the last remaining 13-component convective increment array. However, when cells across the entire computational domain concurrently execute convection and state updates within the same kernel, if cells that finish earlier directly overwrite their own flow fields, neighboring cells that have not yet finished will read erroneous new values when reconstructing interface fluxes. To avoid this neighbor read-write conflict, the program cannot directly overwrite the flow field from the previous substep and must instead allocate an additional 14-component flow-field array (13 conserved variables plus temperature) in global memory to isolate reads from writes.

\begin{figure*}[tbp]
  \centering
  \includegraphics[width=0.98\textwidth]{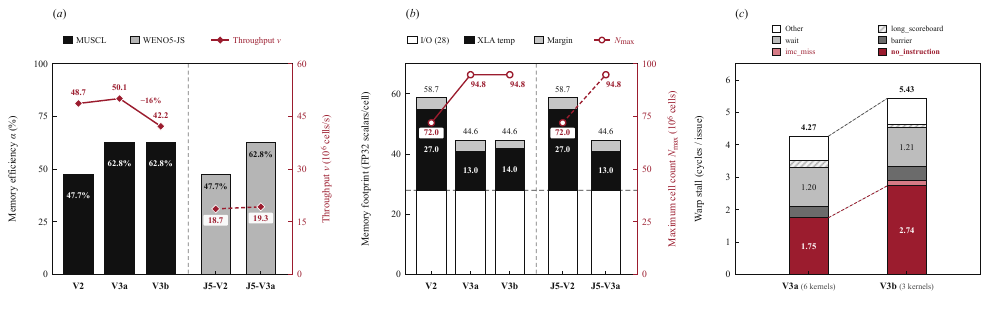}
  \caption{Memory efficiency, throughput, and warp stall profiling of the deeply fused variants (MUSCL family V2, V3a, and V3b; WENO5-JS family J5-V2 and J5-V3a) on a Tesla V100. (\textit{a}) Single-GPU memory efficiency $\alpha$ evaluated against the full-step lower bound ($\underline{K}_{\mathrm{step}} = 28$; bars, left axis; black and gray bars correspond to MUSCL and WENO5-JS, respectively) and steady-state throughput $v$ (line, right axis). (\textit{b}) Per-cell memory footprint breakdown (I/O baseline, XLA temp, and Margin) and maximum grid size $N_{\mathrm{max}}$ (open circles, right axis). (\textit{c}) Breakdown of warp stall cycles for V3a (6 kernels/step) and V3b (3 kernels/step), including instruction fetch wait (\texttt{no\_\-instruction}), constant cache miss (\texttt{imc\_\-miss}), intra-block synchronization (barrier), fixed-latency wait (wait), off-chip memory long-latency stall (\texttt{long\_\-scoreboard}), and other stalls~\cite{nvidia_ncu_2026}.}
  \label{fig:fusion_boundary}
\end{figure*}

Figures~\ref{fig:fusion_boundary}(\textit{a}) and~\ref{fig:fusion_boundary}(\textit{b}) show that the two-kernel scheme (V3a and J5-V3a) represents the optimal fusion strategy balancing capacity and speed, achieving simultaneous improvements in single-GPU grid capacity and computational speed. On the memory side, merging the cell-local computational stages further cuts per-cell temporary storage by more than half from 27.0 to 13.0 FP32 scalars/cell, lifting the memory efficiency $\alpha$ from 47.7\% to 62.8\% and expanding the maximum grid size on a single 16 GB V100 from $72.0 \times 10^6$ to $94.8 \times 10^6$ cells. Notably, this means that a single 16 GB GPU alone can directly accommodate 3D reacting flow simulations with nearly 100 million cells coupled with a 9-species, 19-step detailed chemical mechanism, demonstrating an exceptionally high level of single-GPU memory utilization. Moreover, the fifth-order WENO5-JS version (J5-V3a) matches the second-order V3a identically in both memory footprint and near-hundred-million-cell single-GPU capacity, incurring no additional memory overhead from the higher-order spatial scheme. On the speed side, eliminating repeated reads and writes of the chemical increment and stage conserved variables between kernels further reduces per-step HBM traffic by approximately one-third, leading to a simultaneous small increase in steady-state throughput for both MUSCL and WENO5-JS.

Pushing further toward single-kernel full fusion in V3b results in performance regressions in both capacity and speed. On the memory side, the 14-component double buffering required to prevent read-write race conditions causes per-cell temporary storage to increase from 13.0 to 14.0 FP32 scalars/cell, directly compressing the available memory margin. On the speed side, although off-chip HBM traffic per step is further compressed by more than 40\%, steady-state throughput drops by 16\% (to $42.2 \times 10^6$ cells/s). This demonstrates that such fusion has exceeded the boundary where operator fusion improves performance.

The direct cause of this slowdown is that single-kernel full fusion makes the kernel excessively large, triggering instruction cache overflow: forcibly merging 3D convective reconstruction, detailed chemical reactions, and nonlinear temperature inversion generates an instruction footprint that exceeds the GPU's limited on-chip instruction cache capacity~\cite{jia2018}, substantially prolonging the time compute cores spend waiting for instruction fetches (\texttt{no\_\-instruction}). Given that V3a has already exited the memory bandwidth bottleneck, the memory access latency saved by further compressing memory reads and writes is far from sufficient to offset this instruction fetch overhead, ultimately causing overall computational speed to decline. These results indicate that on actual GPUs, the depth of operator fusion is constrained not only by register capacity, but also by the additional buffering overhead introduced by cross-cell read-write conflicts and the instruction cache bottleneck caused by oversized kernels. Therefore, for explicit GPU CFD solvers, operator fusion should not blindly pursue merging into a single kernel; instead, the fusion boundary should be delineated in alignment with the data access characteristics of the discretization scheme, stopping promptly once the primary memory bandwidth bottleneck has been eliminated.

\subsection{Large-scale GPU-hour cost evaluation model}
\label{sec:cost_eval}
Before extrapolating the model from Section~\ref{sec:efficiency_cost} to large-scale multi-GPU cases, we first conducted a throughput sweep on a single V100 platform across cubic periodic grids ranging from $64^3$ to the maximum computable size for six representative reacting TVD-RK3 variants spanning the entire optimization process (the MUSCL family V0, V2, and V3a, and the WENO5-JS family J5-V0, J5-V2, and J5-V3a). The tests show that starting from $N \geq 192^3$ (approximately $7.08 \times 10^6$ cells), the steady-state single-GPU throughput of each variant remains essentially invariant with respect to grid size, with V3a and J5-V3a stabilizing at approximately $47.9 \times 10^6$ and $18.1 \times 10^6$ cells/s, respectively (see \ref{app:scale_invariance} for details). This indicates that even when multi-GPU parallelization reduces the local grid size per GPU, Eq.~(\ref{eq:cost_model}) can still use the saturated single-GPU throughput $v$ to estimate the per-step wall-clock time, because single-GPU throughput remains essentially constant across this size regime.

\begin{figure*}[tbp]
  \centering
  \includegraphics[width=0.85\textwidth]{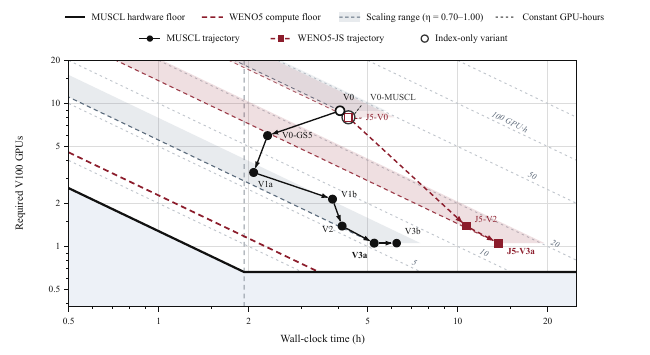}
  \caption{Required GPU count and GPU-hour cost map for a large-scale reacting flow task ($10^8$ grid cells, $10^4$ time steps, Tesla V100 platform). The horizontal axis shows the wall-clock time $T_{\mathrm{wall}}$ (h), and the vertical axis shows the required number of V100 GPUs $P$. Gray dotted lines denote constant GPU-hour contours. The light gray infeasible region in the lower left is bounded by the horizontal state storage floor ($\underline{K}_{\mathrm{step}} = 28$) and two measured compute floors (solid black line for MUSCL and dashed dark red line for WENO5-JS). Black circles, dark red squares, and the open circle correspond to the trajectories of MUSCL (V0--V3b), WENO5-JS (J5-V0--J5-V3a), and V0-MUSCL under ideal scaling, respectively, while the shaded bands represent the predicted envelopes for parallel scaling efficiencies $\eta = 0.70$--$1.00$.}
  \label{fig:gpuhour_cost}
\end{figure*}

With scale invariance established ($v(N_{\mathrm{loc}}) \approx v$; see \ref{app:scale_invariance}), the parallel scaling efficiency $\eta(P)$ in Eq.~(\ref{eq:eta_weak}) coincides numerically with the strong scaling efficiency at fixed total grid size $N_{\mathrm{target}}$. Accordingly, Fig.~\ref{fig:gpuhour_cost} applies the model from Section~\ref{sec:efficiency_cost} to quantify the required GPU count and GPU-hour cost for a representative large-scale 3D reacting flow task ($10^8$ grid cells, $10^4$ time steps). Along the primary second-order MUSCL optimization path ($\mathrm{V0} \to \mathrm{V3a}$), single-GPU memory efficiency rises from 7.4\% to 62.8\%. This reduces the required number of V100 GPUs by approximately 8.5-fold, from 8.9 to 1.05, meaning a single 16 GB GPU can nearly accommodate 100 million cells on its own. Meanwhile, the total GPU-hour cost drops from 35.9 to 5.54 GPU$\cdot$h, the lowest among all tested variants. By contrast, V0-MUSCL, which applies only the index fix, nearly coincides with V0. The trajectory also illustrates the dynamic interplay between capacity and speed. During the early stages ($\mathrm{V0} \to \mathrm{V1a}$), throughput grows faster than capacity, substantially shortening the full-load wall-clock time. Upon reaching V2 and V3a, the sharp reduction in GPU count increases the workload per GPU, causing the full-load wall-clock time to shift slightly rightward. However, when compared along the parallel scaling envelopes, V3a consistently outperforms all other variants in both wall-clock time and total GPU-hours at any given GPU count. Conversely, the over-fused V3b exhibits a horizontal rightward regression on the map. Constrained by the double buffering needed to prevent race conditions, its required GPU count remains at 1.05 (identical to V3a), while the 16\% slowdown from the instruction cache bottleneck extends the full-load wall-clock time to 6.25 h. As a result, its total GPU-hour cost rebounds by 18.9\% to 6.59 GPU$\cdot$h, exceeding even that of the less aggressively fused V2.

Comparing across spatial schemes, the optimized fifth-order WENO5-JS variants (J5-V2 and J5-V3a) lie at the exact same vertical level as the second-order V2 and V3a, demonstrating that the high-order scheme incurs no additional GPU count overhead once intermediate fields are kept on-chip and two-kernel decoupling is applied. Although the higher computational cost of the fifth-order stencil leads to a longer full-load wall-clock time, its total GPU-hour cost still falls by 58.1\%, from 34.4 GPU$\cdot$h in the J5-V0 baseline to 14.4 GPU$\cdot$h. Furthermore, the roughly 8.5-fold reduction in GPU count allows hundred-million-cell simulations that previously required multi-node deployment to be consolidated onto fewer nodes, or even a single multi-GPU node, thereby further reducing cross-node communication overhead on production clusters. Overall, this framework bridges memory lower-bound diagnosis, operator fusion boundary analysis, and compute budget evaluation into a cohesive workflow.

\section{Conclusions}
\label{sec:conclusions}
To evaluate the memory utilization and large-scale computational cost of GPU-accelerated computational fluid dynamics (CFD) solvers, this study establishes a framework-independent analytical framework encompassing theoretical memory lower bounds, memory efficiency, and GPU-hour cost. Starting from the intrinsic storage requirements of numerical algorithms, the framework derives dimensionless memory lower bounds at both the module level and the full-step level. This effectively decouples inherent algorithmic overhead from implementation redundancy and enables the estimation of GPU-hour costs for complete flow simulation tasks directly from memory efficiency.

Applying this framework as a diagnostic and optimization tool to the 3D compressible reacting flow solver JANC, we conducted systematic module-level and full-step memory efficiency evaluations on a single V100 GPU. This analysis pinpointed two primary root causes limiting single-GPU capacity: implementation redundancy within inefficient individual modules and the accumulation of cross-module intermediate data in high-level tensor frameworks. Guided by these diagnostics, we progressively refactored JANC through single-module fixes and operator fusion. While strictly preserving numerical accuracy, this approach substantially reduced global temporary memory consumption and markedly improved both single-GPU memory efficiency and computational throughput, enabling a single 16 GB V100 GPU to directly accommodate detailed reacting flow simulations with nearly 100 million cells. Further performance profiling established the decoupled two-kernel scheme as the optimal balance between capacity and speed.

Building on these results, the cost analysis demonstrates that improving single-GPU memory efficiency directly reduces the number of GPUs required for hundred-million-cell simulations and substantially lowers total GPU-hour costs, highlighting the practical value of this evaluation methodology for solver diagnosis, optimization, and compute resource planning. Future work will apply this framework to cross-compare and diagnose bottlenecks across a broader range of mainstream GPU CFD codes, and extend the theoretical memory lower bounds to additional core numerical modules such as unstructured grids, implicit time integration, and turbulence models, providing broader general-purpose support for code optimization and hardware resource planning in large-scale complex flow simulations.

\appendix
\makeatletter
\@addtoreset{figure}{section}
\@addtoreset{table}{section}
\makeatother

\section{Module-level and full-step storage declaration templates and detailed lower-bound table for JANC modules}
\label{app:templates}
To facilitate extending the theoretical memory lower-bound framework established in Section~\ref{sec:framework} to unstructured grids, adaptive mesh refinement (AMR) grids, and other solver architectures, this appendix provides complete nine-component storage declaration templates at both the module level and the full-step level, denoted as $C = (O_N, X_N, \Omega_N,\allowbreak S_X, S_Y,\allowbreak T_e, S_C,\allowbreak E, M_{\mathrm{peak}})$ and $C_{\mathrm{step}} = (A_N, X_N,\allowbreak \Omega_N, S_{\mathrm{state}},\allowbreak S_{\mathrm{output}}, T_{\mathrm{step}},\allowbreak S_C, E_{\mathrm{step}}, M_{\mathrm{peak}})$, respectively. Table~\ref{tab:appA_contract} uses a four-column comparison format to uniformly list the symbols and declaration conventions of all nine components, with components shared by both levels merged into a single entry. Table~\ref{tab:appA_modules} provides a detailed summary of the mathematical interfaces, port sizes, and theoretical memory lower bounds for the core modules along the JANC 3D baseline path in Section~\ref{sec:janc_arch}.

\begin{table*}[tbp]
  \centering
  \footnotesize
  \setlength{\tabcolsep}{4pt}
  \caption{Nine-component storage declaration comparison template for the module-level ($C$) and full-step level ($C_{\mathrm{step}}$) frameworks.}
  \label{tab:appA_contract}
  \begin{tabularx}{\textwidth}{@{} >{\raggedright\arraybackslash}p{0.10\textwidth} >{\raggedright\arraybackslash}p{0.16\textwidth} >{\raggedright\arraybackslash}p{0.35\textwidth} >{\raggedright\arraybackslash}X @{}}
    \toprule
    \textbf{Symbol} & \textbf{Component} & \textbf{Module-level ($C$)} & \textbf{Full-step level ($C_{\mathrm{step}}$)} \\
    \midrule
    $O_N / A_N$ & Logical and numerical semantics & $O_N$: Specify the single-stage numerical method, boundary rules, and floating-point consistency requirements; if approximate implementations are permitted, also specify the reference solution, error criteria, and tolerances. & $A_N$: Specify the numerical semantics of the complete time-integration scheme, time-step control strategy, nonlinear iterations, chemical and physical limiters, and step-rejection rollback procedures. \\
    \addlinespace[3pt]
    $X_N$ & Valid input domain & \multicolumn{2}{>{\raggedright\arraybackslash}p{0.705\textwidth}@{}}{Declare the value ranges and physical constraints of the input or initial flow fields (e.g., positive density, pressure, and temperature, and non-negative normalized species mass fractions), and specify positivity-preserving fixes, numerical fallbacks, and thermodynamic inversion fallback branches under extreme conditions.} \\
    \addlinespace[3pt]
    $\Omega_N$ & Grid topology and accounting baseline & \multicolumn{2}{>{\raggedright\arraybackslash}p{0.705\textwidth}@{}}{Declare the grid type, geometric topology, number of ghost-cell layers, and definition of the reference size $N$. For cases involving face data or block domain decomposition, specify whether the total face count $N_f$ includes physical boundary faces, halo communication faces, and inter-block seam faces. Use $b = 4\ \mathrm{B}$ (FP32) as the unified accounting baseline, converting other data types according to their actual byte sizes.} \\
    \addlinespace[3pt]
    $S_X / S_{\mathrm{state}}$ & Inputs and full-domain state & $S_X$: List the storage location, data shape, data type, and byte count of each interface input field; all inputs remain resident and read-only throughout the execution window. & $S_{\mathrm{state}}$: List the stage conserved variables $U$, cross-stage auxiliary states $A$, and their byte counts maintained across the full step; specify the read-write partial order, update sequence, and historical states required for step-rejection rollback. \\
    \addlinespace[3pt]
    $S_Y / S_{\mathrm{output}}$ & Independent output data & $S_Y$: List the storage location, dimensions, and byte count of each module output; upon completion, all outputs are fully written to independent global memory buffers, with no overlap among outputs or between outputs and inputs $S_X$. & $S_{\mathrm{output}}$: List the end-of-step output data delivered upon completing a single step and their byte counts; upon completion, they are fully stored in global memory without overlapping the initial input data. \\
    \addlinespace[3pt]
    $T_e / T_{\mathrm{step}}$ & Execution window and multi-step state retention & $T_e$: Define the observation window $[t_0, t_{\mathrm{end}}]$, where $t_0$ is the moment inputs and resident data are in place, and $t_{\mathrm{end}}$ is the moment outputs are completely written while inputs have not yet been released. & $T_{\mathrm{step}}$: List the start and end order of each computational substep or iteration, indicating the initial flow fields, historical states, or intermediate working vectors that must be simultaneously retained during integration; specify termination conditions if step-rejection retries are included. \\
    \addlinespace[3pt]
    $S_C$ & Resident supporting data & \multicolumn{2}{>{\raggedright\arraybackslash}p{0.705\textwidth}@{}}{Specify the data type, byte count, and lifetime of auxiliary data such as geometric metrics, global topology indices, and thermochemical constant tables, distinguishing among explicit port arguments, full-lifecycle resident supporting structures, and stage-specific dynamic global workspaces.} \\
    \addlinespace[3pt]
    $E / E_{\mathrm{step}}$ & Permitted optimizations and overwrite conditions & $E$: Specify permitted optimizations, such as fusion, tiling, reordering, local recomputation, and workspace reuse, as well as the external outputs that must be stored in global memory; inputs remain read-only by default, with no data compression or host memory staging. & $E_{\mathrm{step}}$: Specify whether in-place overwriting of input data is permitted, along with the scope of kernel fusion, local recomputation, and overwrite reuse of old data; per Assumption 1, no data compression or host memory staging is used. \\
    \addlinespace[3pt]
    $M_{\mathrm{peak}}$ & Peak memory accounting rules & \multicolumn{2}{>{\raggedright\arraybackslash}p{0.705\textwidth}@{}}{Geometric and topological data scaling with grid size $N$ are counted in $S_C$, whereas $O(1)$ constants on uniform Cartesian grids do not scale with $N$. The same memory block referenced by multiple variable names is counted only once. Temporary local variables used and discarded within a single cell or face are excluded from the theoretical lower bound. The measured peak is taken as the maximum global memory occupancy during execution.} \\
    \bottomrule
  \end{tabularx}
\end{table*}

\begin{table*}[tbp]
  \centering
  \footnotesize
  \setlength{\tabcolsep}{4pt}
  \caption{Interfaces and memory lower bounds of the core JANC modules.}
  \label{tab:appA_modules}
  \begin{tabularx}{\textwidth}{@{} >{\raggedright\arraybackslash}p{0.18\textwidth} >{\raggedright\arraybackslash}p{0.18\textwidth} c c >{\raggedright\arraybackslash}X c @{}}
    \toprule
    \textbf{Module} & \textbf{Mathematical mapping interface} & \makecell[t]{\textbf{Input size $S_X$}\\\textbf{(FP32 scalars)}} & \makecell[t]{\textbf{Output size $S_Y$}\\\textbf{(FP32 scalars)}} & \textbf{Boundary conditions and local variables} & \makecell[t]{\textbf{Lower bound}\\\textbf{$\underline{K}_{\mathrm{mod}}$}} \\
    \midrule
    \textcircled{\scriptsize 1} Boundary and ghost-cell padding (M3) & $(U, A) \to (U_g, A_g)$ & $15N$ & $15N_g$ & Supports periodic, static pressure/mass flow inlet, pressure outlet, slip/no-slip/moving wall, and zero-gradient boundaries; output includes the interior field and 3 ghost layers. & $15(1 + r_g)$ \\
    \addlinespace[3pt]
    \textcircled{\scriptsize 2} Conserved-to-primitive conversion (M4) & $(U_g, A_g) \to q_g$ & $15N_g$ & $13N_g$ & Outputs mixture density, three velocity components, static pressure, and 8 independent species mass fractions; speed of sound is excluded from the reconstruction input port. & $28r_g$ \\
    \addlinespace[3pt]
    \textcircled{\scriptsize 2} Spatial reconstruction (first-order M11, MUSCL M2, WENO5-JS M12) & $q_g \to (q_L, q_R)$ & $13N_g$ & $26N_f$ & Reads 1, 2, and 3 normal ghost layers, respectively, while the source code uniformly accepts the full padded field; slopes, limiters, and WENO weights are face-local variables. & $13r_g + 26r_f$ \\
    \addlinespace[3pt]
    \textcircled{\scriptsize 2} Godunov face flux (HLL, HLLC, HLLC+, AUSMPW+; M5--M8) & $(q_L, q_R) \to F$ & $26N_f$ & $13N_f$ & All four schemes output 13-component face fluxes in three directions; characteristic wave speeds, star-region states, and Mach number weights are computed and consumed within the face-local frame. & $39r_f$ \\
    \addlinespace[3pt]
    \textcircled{\scriptsize 2} Flux divergence (M13) & $F \to -\nabla_h \cdot F$ & $13N_f$ & $13N$ & Computes the cell flux divergence from adjacent face flux differences and uniform grid spacing; intermediate accumulators satisfy Assumption 2 and are treated as cell-local variables. & $13 + 13r_f$ \\
    \addlinespace[3pt]
    \textcircled{\scriptsize 3} Detailed chemistry: point-implicit GS5 (M1) & $(U, A) \to \Delta U_{\mathrm{chem}}$ & $15N$ & $13N$ & Output chemical increment already incorporates $\Delta t$ (the first 5 channels are zero); reaction rates, the $8 \times 8$ local Jacobian, and iteration variables are all constructed cell-locally. & $28$ \\
    \addlinespace[3pt]
    \textcircled{\scriptsize 3} NASA7 thermophysics (M10) & $(T, Y_{1:8}) \to (c_p, \gamma, h, R, \partial_T c_p)$ & $9N$ & $5N$ & Accounted for with all five outputs; the mixture gas constant $R$ supports \texttt{constant} or $Y$-dependent modes, and polynomials are evaluated cell-locally. & $14$ \\
    \addlinespace[3pt]
    \textcircled{\scriptsize 3} Halley7 temperature inversion (M9) & $(e, Y_{1:8}, T_{\mathrm{in}}) \to (\gamma, T_{\mathrm{out}})$ & $10N$ & $2N$ & Extracts specific internal energy and species mass fractions from the updated conserved variables $U$, using the previous stage temperature as the initial guess. & $12$ \\
    \bottomrule
  \end{tabularx}
\end{table*}

\section{Verification of solver physical correctness and cross-version equivalence}
\label{app:verification}
This appendix supplements the initial and boundary conditions, reference solutions, and quantitative results from Section~\ref{sec:protocol}. All four test cases employ 3D periodic boundary conditions and the 9-species, 19-step Jachimowski $\mathrm{H_2/O_2/N_2}$ mechanism~\cite{jachimowski1988,zhang2022}, covering V0, V2, V3a, and V3b for MUSCL, as well as J5-V0, J5-V2, and J5-V3a for WENO5-JS.

\subsection{Accuracy verification of core modules: 0D adiabatic ignition and 1D smooth entropy wave advection}
\label{app:verif_core}
To verify the baseline accuracy of chemical source term integration, thermodynamic inversion, and spatial convective reconstruction, we conduct 0D constant-volume adiabatic ignition~\cite{jachimowski1988} and 1D smooth entropy wave advection~\cite{jiang1996} tests. For the 0D constant-volume adiabatic ignition case, a uniform quiescent $8^3$ 3D periodic domain is filled with a stoichiometric $\mathrm{H_2/O_2/N_2}$ premixed gas (molar ratio 2:1:3.76) at an initial temperature of 1100 K and an initial pressure of 101,325 Pa, and integrated to four times the reference ignition delay ($\tau_{\mathrm{ig}} \approx 71.0\ \mu\mathrm{s}$). The reference solution is obtained by integrating a constant-volume adiabatic reactor with the same mechanism using a double-precision (FP64) stiff ODE solver~\cite{goodwin2024,virtanen2020}. For the 1D smooth entropy wave advection case, a uniform static pressure (101,325 Pa), a constant velocity (100 m/s), and a sinusoidal temperature perturbation along a single axis, $T(x) = 320 + 20\sin(2\pi x / L)\ \mathrm{K}$, are imposed on a 3D periodic domain of side length $L = 0.01\ \mathrm{m}$ and advanced for 100 $\mu$s. The reference solution is the analytical pure advection solution in the zero-chemistry limit, cell-averaged via four-point Gauss--Legendre quadrature.

\begin{figure*}[tbp]
  \centering
  \includegraphics[width=0.92\textwidth]{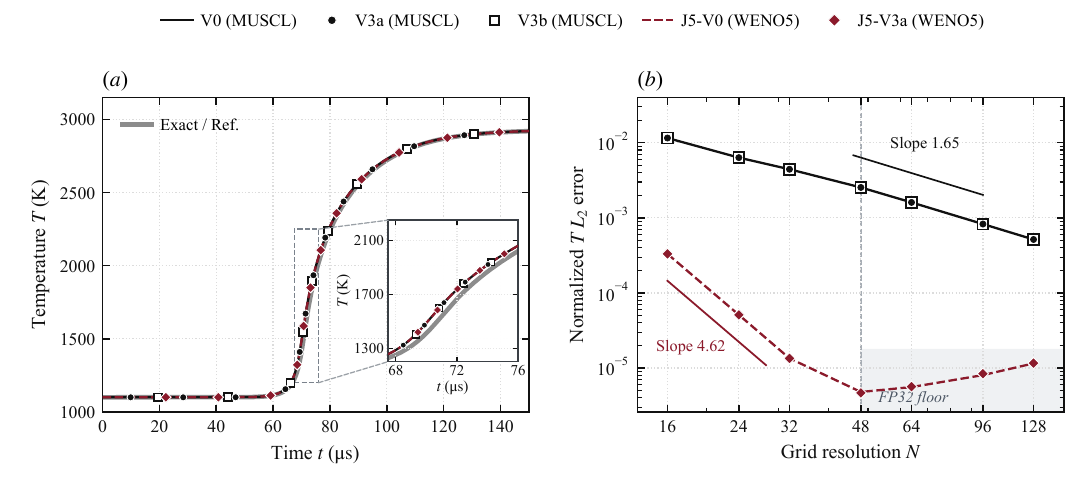}
  \caption{Verification of core module physical accuracy and cross-version equivalence (9-species, 19-step $\mathrm{H_2/O_2/N_2}$ mechanism, FP32). The top legend indicates the reference solution (Exact / Ref.) and representative variants (V0, V3a, V3b, J5-V0, and J5-V3a). (\textit{a}) Temperature evolution $T(t)$ (K) for 0D constant-volume adiabatic ignition compared against the FP64 stiff ODE reference solution, with the inset zooming in on the steep rise interval $t = 68$--$76\ \mu\mathrm{s}$. (\textit{b}) Log--log convergence curves of the normalized temperature $L_2$ error with respect to grid resolution $N = 16$--$128$ for 1D smooth entropy wave advection, showing the convergence orders of MUSCL (slope 1.65) and WENO5-JS (slope 4.62), as well as the FP32 round-off noise regime (FP32 floor) for $N \geq 48$.}
  \label{fig:appB_acc}
\end{figure*}

Figure~\ref{fig:appB_acc} presents the results of these two verification tests. In the 0D constant-volume adiabatic ignition case (Fig.~\ref{fig:appB_acc}(\textit{a})), spatial gradients are identically zero, isolating the point-implicit GS5, TVD-RK3, and NASA7/Halley7 thermodynamic inversion modules. Across all seven variants, the temperature histories closely match the double-precision ODE reference solution, with equilibrium temperature and pressure deviations below 0.01\% and strict conservation of mass and total energy throughout the simulation. Halving the time step reduces the ignition delay error by half, consistent with the first-order temporal accuracy of point-implicit chemical integration. In the 1D smooth entropy wave advection case (Fig.~\ref{fig:appB_acc}(\textit{b})), second-order MUSCL converges monotonically across the entire grid sequence. Due to local order degradation of the TVD slope limiter at smooth extrema, the temperature $L_2$ convergence slope is approximately 1.65 (with an $L_1$ order of approximately 1.84). The fifth-order WENO5-JS family achieves a measured convergence slope of 4.62 on coarse grids, demonstrating a clear high-order accuracy advantage before reaching the FP32 single-precision multi-step round-off noise plateau as the grid is refined to $N \geq 48$.

\subsection{Verification of strong discontinuity capturing and chemical reaction coupling: shock tube and 1D ZND detonation wave}
\label{app:verif_shock}
To verify the end-to-end computational accuracy of strong shock capturing and strongly coupled reacting flows, we conduct high-Mach pure $\mathrm{N_2}$ symmetric inert shock tube~\cite{sod1978,toro2009} and 1D self-sustaining ZND detonation wave~\cite{jachimowski1988,lee2008} tests. For the high-Mach shock tube case, two symmetric diaphragms are placed in a 1.0 m long 3D periodic domain ($1024 \times 8 \times 8$), with the high- and low-pressure sections of pure nitrogen initialized at (150 atm, 2500 K) and (1 atm, 300 K), respectively. After diaphragm rupture, a strong shock wave with $M_s \approx 4.44$ forms, spanning the 1000 K piecewise breakpoint of the NASA7 polynomials, and is advanced to 0.1075 ms. The reference solution is obtained from an FP64 exact Riemann solver based on the thermally perfect NASA7 equation of state~\cite{toro2009}. For the 1D self-sustaining ZND detonation wave case, a preheated stoichiometric $\mathrm{H_2/O_2/N_2}$ mixture in the physically weakly pulsating regime (unburned initial state $T_u = 500\ \mathrm{K}$ and $p_u = 101,325\ \mathrm{Pa}$, with a theoretical induction length of $L_{\mathrm{ind}} = 181.1\ \mu\mathrm{m}$) is initialized with a symmetric ZND profile in a $4096 \times 8 \times 8$ 3D periodic domain (spatial resolution of 16 cells per $L_{\mathrm{ind}}$) and integrated continuously for 6,912 steps (propagating approximately $98L_{\mathrm{ind}}$). The theoretical reference solution is obtained from FP64 Chapman--Jouguet (CJ) equilibrium calculations and steady ZND ODE integration using the same mechanism~\cite{lee2008}.

\begin{figure*}[tbp]
  \centering
  \includegraphics[width=0.92\textwidth]{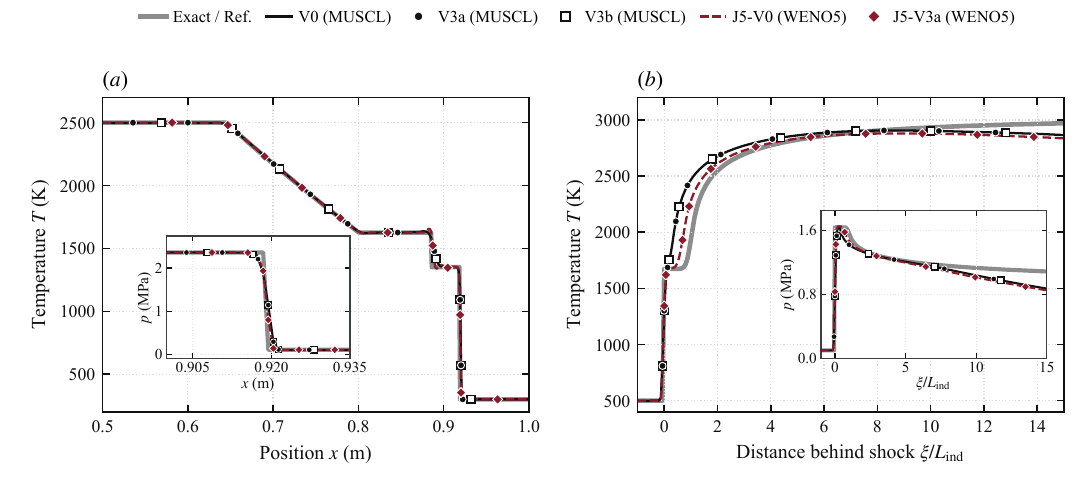}
  \caption{Verification of strong discontinuity capturing and end-to-end reacting flow coupling (9-species, 19-step $\mathrm{H_2/O_2/N_2}$ mechanism, FP32; legend same as Fig.~\ref{fig:appB_acc}). (\textit{a}) Temperature profile $T(x)$ (K) of the high-Mach pure $\mathrm{N_2}$ symmetric shock tube ($1024 \times 8 \times 8$, $x = 0.5$--$1.0\ \mathrm{m}$) compared against the NASA7 thermally perfect exact Riemann solution, with the inset showing pressure $p(x)$ (MPa) across the leading shock region ($x = 0.905$--$0.935\ \mathrm{m}$). (\textit{b}) Shock-aligned temperature and pressure profiles (main panel: temperature $T$; inset: pressure $p$) of the 1D self-sustaining ZND detonation wave after 6,912 steps compared against the steady ZND theoretical solution, plotted against the normalized distance behind the shock front $\xi / L_{\mathrm{ind}}$.}
  \label{fig:appB_shock}
\end{figure*}

Figure~\ref{fig:appB_shock} demonstrates the accuracy of strong discontinuity capturing and end-to-end strongly coupled reacting flow simulations. In the high-Mach pure $\mathrm{N_2}$ symmetric shock tube case (Fig.~\ref{fig:appB_shock}(\textit{a}), with a post-rupture shock Mach number of $M_s \approx 4.4$), all variants accurately reproduce the positions of the rarefaction wave, contact discontinuity, and leading strong shock, showing close agreement with the exact thermally perfect Riemann solution. In particular, the fifth-order WENO5-JS scheme sharply captures the strong shock within 3--4 grid cells with minimal pressure overshoot and no unphysical numerical oscillations. In the 1D self-sustaining ZND detonation wave case (Fig.~\ref{fig:appB_shock}(\textit{b})), continuous integration over 6,912 steps fully exercises the entire pipeline of strong shocks, detailed chemical heat release, and high-temperature thermodynamic inversion. During steady propagation, the average detonation velocities of both the MUSCL and WENO5-JS families agree closely with the theoretical CJ velocity $D_{\mathrm{CJ}}$. The shock-aligned temperature and pressure profiles accurately capture the shock jump, the von Neumann spike, and the main exothermic reaction zone, with the low-dissipation WENO5-JS scheme resolving the induction plateau noticeably closer to the steady ZND theoretical solution. In the trailing region behind the wave ($\xi / L_{\mathrm{ind}} > 5$), the temperature and pressure fall slightly below the ideal steady ZND plateau due to the centered Taylor rarefaction wave following the freely propagating detonation, consistent with real gas dynamics.

\subsection{Multi-step cross-version equivalence and 3D isotropy verification}
\label{app:verif_equiv}
Across all four test cases, the conserved variables and temperature of V3a and V3b relative to V2, as well as J5-V3a relative to J5-V2, are bitwise identical ($L_2 = 0$). Rotating the smooth entropy wave and detonation cases along the $x$, $y$, and $z$ directions also yields bitwise identical results, confirming the isotropy of the periodic indexing across all three directions. Relative to the corresponding pure JAX baselines of the same order (V0 or J5-V0), the normalized $L_2$ differences of the fused variants across both the full domain and the reaction zone are $10^{-6}$--$10^{-5}$, consistent with floating-point operation ordering differences in FP32.

\section{Supplementary verification of single-GPU throughput scale invariance}
\label{app:scale_invariance}
\begin{figure}[tbp]
  \centering
  \includegraphics[width=\columnwidth]{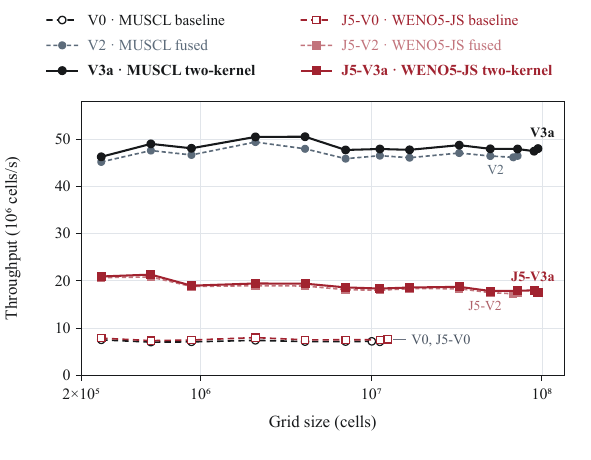}
  \caption{Single-GPU steady-state cell-update throughput scaling sweep on a Tesla V100 for six representative reacting TVD-RK3 variants (V0, V2, and V3a for MUSCL; J5-V0, J5-V2, and J5-V3a for WENO5-JS) across cubic periodic grids ($64^3$--$456^3$, FP32, default memory pool preallocation mode). Black circles and dark red squares correspond to MUSCL and WENO5-JS, respectively. Dashed lines with open markers, short-dashed lines, and thick solid lines represent the baseline, full-pipeline fused, and optimal decoupled two-kernel variants, respectively.}
  \label{fig:appC_scale}
\end{figure}

To verify the applicability of approximating $v(N_{\mathrm{loc}})$ with the saturated single-GPU baseline throughput $v$ in Eq.~(\ref{eq:cost_model}) of Section~\ref{sec:efficiency_cost} during multi-GPU scaling (where the local grid size per GPU satisfies $N_{\mathrm{loc}} < N_{\mathrm{max}}$), we selected six representative reacting TVD-RK3 variants spanning the entire optimization trajectory: V0, V2, and V3a from the MUSCL family, and J5-V0, J5-V2, and J5-V3a from the WENO5-JS family. Using a single Tesla V100 GPU, we conducted a steady-state throughput sweep across cubic periodic grids ranging from $64^3$ (approximately $2.6 \times 10^5$ cells) up to the maximum computable size for each variant (reaching $456^3$, or approximately $9.48 \times 10^7$ cells). The results are presented in Fig.~\ref{fig:appC_scale}.

As shown in Fig.~\ref{fig:appC_scale}, across a grid sweep spanning nearly two orders of magnitude, none of the variants exhibit significant degradation in steady-state throughput as the local grid size decreases. In particular, starting from $N \geq 192^3$ (approximately $7.08 \times 10^6$ cells), the steady-state throughput of the decoupled two-kernel variants V3a and J5-V3a remains steady at approximately $47.9 \times 10^6$ and $18.1 \times 10^6$ cells/s, respectively, while V2, J5-V2, and the baseline variants also maintain constant plateaus. This confirms that for the $10^8$-cell task in Section~\ref{sec:cost_eval}, within the typical multi-GPU deployment regime where the local grid size per GPU stays above approximately $7 \times 10^6$ cells, single-GPU throughput satisfies the scale invariance condition $v(N_{\mathrm{loc}}) \approx v$. Consequently, Eq.~(\ref{eq:cost_model}) can be applied directly to evaluate multi-GPU wall-clock time and GPU-hour costs.

\section*{Acknowledgments}
The authors acknowledge the support from the National Natural Science Foundation of China (Grant No. 12441201) and Young Scientists Fund of the National Natural Science Foundation of China (Grant No. 52306152).

\section*{Declaration of competing interest}
The authors declare that they have no known competing financial interests or personal relationships that could have appeared to influence the work reported in this paper.

\section*{Code availability}
The optimized solver source code (V3a) is publicly available at \url{https://github.com/AllinSim/JANC-MemOpt}. To help practitioners quickly apply the proposed memory-efficiency analysis and optimization methodology to their own solvers, the repository also includes reusable agent skills (structured guidelines and workflows for large language model coding assistants).

\bibliographystyle{elsarticle-num}
{\raggedright
\bibliography{references}
}

\end{document}